\pdfoutput=1
\documentclass[preprint,11pt,a4paper,nopreprintline]{elsarticle}
\usepackage[T1]{fontenc}
\usepackage[utf8]{inputenc}
\usepackage[lmargin=52pt,rmargin=52pt,top=15mm,bottom=15mm,includefoot]{geometry}
\usepackage{amsmath,amssymb,bm}
\usepackage{graphicx}
\usepackage{booktabs,tabularx,array}
\usepackage{float}
\usepackage{algorithm}
\usepackage{algpseudocode}
\usepackage[hidelinks]{hyperref}

\begin{document}
\begin{frontmatter}

 \title{BLEND-PINN: Bi-network Learning of Equation-wise Residual Weights for Hyperbolic Conservation and Balance Laws}

\author[vnit]{Anju Bedwal}
\author[vnit]{Naga Raju Gande}
\ead{gnagaraju@mth.vnit.ac.in}
\author[delft]{Alexander Heinlein}

\address[vnit]{Department of Mathematics, Visvesvaraya National Institute of Technology, Nagpur, Maharashtra-440010, India}
\address[delft]{Delft Institute of Applied Mathematics (DIAM), Delft University of Technology (TU Delft), Mekelweg 4, 2628 CD Delft, Netherlands}

\begin{abstract}
Physics-informed neural networks (PINNs) represent the solution by a smooth function and penalize the strong-form residual pointwise, whereas solutions of hyperbolic conservation and balance laws may be discontinuous and satisfy the equations only in a weak sense. Uniform pointwise enforcement near shocks and contact discontinuities can therefore smooth the predicted solution excessively. We propose BLEND-PINN (Bi-network, Learned, Equation-wise, Normalized, Detached), a physics-informed neural network in which a solution network approximates the physical state, while an auxiliary network learns bounded, equation-wise weights for the governing residuals. The auxiliary network is driven only by detached, normalized descriptors of the predicted solution, namely spatial gradients, local state variations, and flow compression; neither a prescribed weighting function nor the residual itself is used as input. A positive weight floor and a normalized loss keep every equation active throughout the domain, while enforcement is relaxed where the descriptors are large. The method is evaluated on one- and two-dimensional shallow water, Burgers, and Euler problems involving shocks, contact discontinuities, rarefactions, source terms, and high-frequency oscillations, including the Woodward--Colella interacting blast waves. Ablation studies on the dam-break and Shu--Osher problems compare the learned weights with unit weights and examine the contribution of each descriptor.
\end{abstract}

\begin{keyword}
Physics-informed neural networks \sep Hyperbolic conservation laws  \sep Shock capturing  \sep Bi-network architecture \sep Euler equations \sep Solution descriptors
\end{keyword}

\end{frontmatter}

\section{Introduction}
\label{sec:introduction}

The use of neural networks for solving differential equations dates back to the
1990s, when Dissanayake and Phan-Thien~\cite{dissanayake1994neural} and Lagaris
et al.~\cite{lagaris1998artificial} developed neural network approximations for
boundary and initial value problems. These ideas were later developed into
physics-informed neural networks (PINNs) by Raissi et
al.~\cite{raissi2019physics}. In a standard PINN, the unknown solution is
approximated by a neural network, and the derivatives required to evaluate the
residual of the governing partial differential equation (PDE) are computed
through automatic differentiation~\cite{wengert1964simple,Baydin2018}. The
network parameters are determined by minimizing a loss function comprising the
PDE residual and the errors in the prescribed initial and boundary conditions.
PINNs have since been applied to a wide range of forward and inverse
problems~\cite{raissi2019physics,karniadakis2021physics}.

In this work, we consider hyperbolic conservation and balance laws, whose
solutions may develop discontinuities even from smooth initial data. Shocks and
contact discontinuities pose particular difficulties for the standard PINN
formulation, partly because the neural network approximation and the physical
solution differ in regularity. A neural network with smooth activation
functions, such as the hyperbolic tangent, produces a smooth approximation,
whereas the solution may be discontinuous. Across a discontinuity, the governing
equations are satisfied only in the weak sense, and the pointwise derivatives
appearing in their differential form are generally
undefined~\cite{mao2020highspeed,deryck2024wpinns,leveque2002finite,toro2013riemann}.

A smooth neural network can therefore approximate a shock only through a steep
but continuous transition. As this transition becomes sharper, the resulting
large derivatives lead to substantial pointwise residuals, even when the shock
is accurately located. Minimizing these residuals may favour a smoother
approximation at the expense of resolving the
discontinuity~\cite{mao2020highspeed,deryck2024wpinns}. This raises the question
of how strongly the governing equations should be enforced near discontinuities
while maintaining their enforcement in smooth regions.

Several approaches address these difficulties by changing the formulation of the
residual. Conservative PINNs (cPINNs) divide the computational domain into
subdomains and enforce flux continuity across their
interfaces~\cite{jagtap2020conservative}. Variational PINNs introduce test
functions to formulate the governing equations in a variational
setting~\cite{kharazmi2021hpvpinns}. For hyperbolic conservation laws, weak
PINNs (wPINNs) employ entropy inequalities to approximate physically admissible
weak solutions~\cite{deryck2024wpinns,chaumet2024improving}. Control-volume
formulations enforce conservation over space-time control volumes and can
incorporate thermodynamic admissibility
conditions~\cite{patel2022thermodynamic}. Least-squares neural network (LSNN)
methods for scalar hyperbolic conservation laws combine a least-squares
formulation with numerical approximations of the differential operator that
account for the presence of discontinuities~\cite{cai2022least,cai2023least}.

Other approaches retain the differential formulation and modify its behaviour
near nonsmooth regions. Adaptive artificial viscosity PINNs introduce a
learnable dissipative mechanism near shocks~\cite{coutinho2023adaptive}, whereas
gradient-annihilated PINNs (GA-PINNs) reduce the contribution of the physics loss
in regions of large solution gradients through a prescribed gradient-dependent
weighting function~\cite{ferrersanchez2024gradient}. Weighted-equation PINNs
(PINNs-WE) multiply the governing equations by a prescribed weight that decreases
with the local compression and supplement the strong form with Rankine--Hugoniot
and global conservation constraints~\cite{liu2024discontinuity}. UM-PINN
attenuates the residual through a shared, gradient-based scalar mask and balances
the loss terms with learnable task-level weights~\cite{zhao2026um}. Explicit
discontinuity representations and coordinate transformations provide alternative
strategies~\cite{lorin2024nondiffusive,chen2025coordinate}. Related
feature-tracking PINNs, demonstrated so far for steady viscous problems, compose
the network with a trainable analytical coordinate map that clusters collocation
points inside boundary layers~\cite{thakur2026feature}.

A large spatial gradient, however, does not uniquely characterize the local wave
structure. Strong gradients occur at shocks and contacts, but also within steep
rarefactions and resolved high-frequency waves. Moreover, different physical
variables can behave differently across the same wave; for example, density is
discontinuous across an Euler contact, while velocity and pressure remain
continuous. Consequently, a residual weight prescribed from a single gradient- or
compression-based measure may not distinguish physically different local
structures.

Adaptive loss weighting offers another direction for improving PINN training.
Self-adaptive PINNs assign trainable weights to individual training
points~\cite{mcclenny2023selfadaptive}, whereas loss-attentional PINNs
(LA-PINNs) generate pointwise weights with separate networks that take the
squared point errors as input~\cite{song2024lossattentional}. For hyperbolic
problems, however, a large residual is ambiguous: it may arise from an inaccurate
prediction or from the smooth approximation of a correctly located discontinuity.
Other studies address imbalances between the terms of the PINN objective through
gradient statistics and neural tangent kernel
analysis~\cite{wang2021understanding,wang2022ntk}. These approaches primarily
address optimization difficulties, whereas the present work learns spatially
varying, equation-wise residual weights from the local structure of the predicted
solution.

Motivated by these considerations, we propose BLEND-PINN (Bi-network, Learned,
Equation-wise, Normalized, Detached), a physics-informed neural network that
separates the identification of local solution features from the weighting of the
governing equation residuals. A solution network (SolutionNet) approximates the
physical state. From its current prediction, we evaluate normalized spatial
gradients, differences in the predicted physical variables at symmetrically
located neighbouring points and, where applicable, local flow compression. These
descriptors provide complementary information about the steepness of the
solution, its variation over a small spatial interval, and the compressive
behaviour of the flow.

An auxiliary network (AuxNet) takes these descriptors as inputs and learns a
separate residual weight for each governing equation at every collocation point.
In the compressible Euler equations, for instance, the mass, momentum, and energy
residuals may receive different weights at the same location and time. Solution
gradients, flow compression, and local jumps have been used in earlier studies to
identify regions of rapid
variation~\cite{ferrersanchez2024gradient,liu2024discontinuity,zhao2026um}. The
proposed approach combines such quantities and learns their relationship with the
individual residual weights instead of prescribing a weighting function. In
contrast to LA-PINNs, the governing equation residuals are excluded from the
inputs to the weighting network, although they contribute to its training through
the common loss function.

Learning the residual weights introduces an additional difficulty. Without
suitable restrictions, AuxNet could reduce the physics loss simply by assigning
small weights throughout the computational domain. To avoid this behaviour, the
weighted PDE loss is normalized separately for each governing equation by the sum
of its weights. A positive lower bound on the weights ensures that each governing
equation continues to contribute to the physics loss. In regions where the
descriptors are small, an additional regularization term encourages the weights
to approach unity.

The descriptors are updated from the current SolutionNet prediction at every
training iteration. During backpropagation, a stop-gradient operation suppresses
their derivatives with respect to the SolutionNet parameters. The residual
weights are therefore treated as fixed when SolutionNet is updated, while the
parameters of both networks are optimized jointly through a common objective.
Since the descriptors are obtained from the predicted solution, inaccuracies in
the prediction may also affect the learned weights. Furthermore, the proposed
approach retains the strong-form evaluation of the governing equations and
inherits the regularity limitations of the underlying neural network
approximation. It does not explicitly enforce integral conservation across
discontinuities or guarantee entropy admissibility.

The main contributions of this work are summarized as follows:
\begin{itemize}
    \item We develop BLEND-PINN, a bi-network framework in which the
    identification of local solution features is separated from the adaptive
    enforcement of the governing equations.

    \item In contrast to prescribed gradient- or compression-based weighting, the
    formulation learns spatially and temporally varying weights for the
    individual governing equations from complementary, detached solution
    descriptors, without using the residuals as inputs.

    \item Trivial suppression of the residuals is counteracted by an
    equation-wise normalized loss, a positive weight floor, and a regularization
    term that drives the weights towards unity where the descriptors are small.

    \item The method is assessed on one- and two-dimensional hyperbolic
    conservation and balance laws, including the Woodward--Colella interacting
    blast-wave problem, and the roles of the individual descriptors and of the
    main parameters are examined through ablation and sensitivity studies.
\end{itemize}

The remainder of the paper is organized as follows.
Section~\ref{sec:methodology} presents the governing equations and the proposed
neural network architecture, followed by the construction of the solution
descriptors, the adaptive loss function, and the training procedure.
Section~\ref{sec:numerical} examines the performance of the method on shallow
water problems with and without bottom topography, the two-dimensional inviscid
Burgers equation, the Sod, Shu--Osher, and Woodward--Colella Euler benchmarks, and
the two-dimensional Riemann and Rayleigh--Taylor problems. The effect of the
adaptive residual weighting is investigated through ablation and sensitivity
studies for the dam-break problem, and the contributions of the three descriptors
are examined through an ablation study for the Shu--Osher problem, which combines
shock compression with high-frequency oscillations. Finally,
Section~\ref{sec:conclusion} summarizes the principal findings, discusses the
limitations of the proposed approach, and outlines directions for future work.

\section{Methodology} \label{sec:methodology}

We consider a general system of hyperbolic balance laws
\begin{equation}
    \frac{\partial \mathbf{U}}{\partial t}
    + \nabla_{\mathbf{x}}\!\cdot\mathbf{F}(\mathbf{U})
    = \mathbf{S}(\mathbf{U},\mathbf{x}), \;(\mathbf{x},t)\in\Omega\times(0,T],
    \label{eq:general_balance_law}
\end{equation}
supplemented by
\begin{equation*}
    \mathbf{U}(\mathbf{x},0)=\mathbf{U}_0(\mathbf{x}),\; \mathbf{x}\in\Omega,
\end{equation*}
and the boundary condition
\begin{equation*}
    \mathcal{B}[\mathbf{U}](\mathbf{x},t) = \mathbf{g}(\mathbf{x},t),\; (\mathbf{x},t)\in\partial\Omega\times(0,T].
\end{equation*}
Here $\mathbf{U}\in\mathbb{R}^{m}$ denotes the conservative state,
$\mathbf{F}\in\mathbb{R}^{m\times d}$ the physical flux, $\mathbf{S}\in\mathbb{R}^{m}$ a source term. Eq.~\eqref{eq:general_balance_law} reduces to a hyperbolic
conservation law when $\mathbf{S}=\mathbf{0}$, while its general balance law form accounts for nonzero source terms, as in the shallow water problem considered in Section~\ref{subsec:swe_topography}. Here $\mathcal{B}$ denotes a boundary operator, and this notation includes prescribed, transmissive, reflecting, and periodic boundary conditions.

\subsection{From vanilla PINN to adaptive residual enforcement}
\label{subsec:pinn_to_adaptive}
We first introduce the vanilla PINN formulation for
Eq.~\eqref{eq:general_balance_law}. Let $\mathcal{N}_{\theta}$,
hereafter referred to as SolutionNet, denote a neural
network with trainable parameters $\theta$. The network
takes the spatial coordinates $\mathbf{x}$ and time $t$
as inputs and approximates the primitive variables as
\[
    \mathbf{q}_{\theta}(\mathbf{x},t)
    =\mathcal{N}_{\theta}(\mathbf{x},t).
\]
The corresponding vector of conserved variables is
obtained by a problem-specific differentiable
transformation $\mathcal{T}$,
\begin{equation}
    \mathbf{U}_{\theta}(\mathbf{x},t)
    =\mathcal{T}\big(\mathbf{q}_{\theta}(\mathbf{x},t)\big).
    \label{eq:variable_transformation}
\end{equation}
For example, for the one-dimensional shallow water
equations, the network predicts the water depth $h$
and velocity $u$, whereas for the one-dimensional
compressible Euler equations, it predicts the density
$\rho$, velocity $u$ and pressure $p$. The corresponding
transformations are
\[
\begin{aligned}
\text{Shallow water equations:}\qquad
&\mathbf{q}_{\theta}=
\begin{pmatrix}
h\\ u
\end{pmatrix},
\qquad
\mathbf{U}_{\theta}=
\begin{pmatrix}
h\\ hu
\end{pmatrix},
\\[6pt]
\text{Euler equations:}\qquad
&\mathbf{q}_{\theta}=
\begin{pmatrix}
\rho\\ u\\ p
\end{pmatrix},
\qquad
\mathbf{U}_{\theta}=
\begin{pmatrix}
\rho\\
\rho u\\
\dfrac{p}{\gamma-1}+\dfrac{1}{2}\rho u^2
\end{pmatrix},
\end{aligned}
\]
where $\gamma$ denotes the ratio of specific heats.
For scalar conservation laws, $\mathcal{T}$ is the
identity mapping.

The strong-form governing residual is evaluated by automatic differentiation,
\begin{equation*}
    \mathbf{R}_{\theta} = \frac{\partial\mathbf{U}_{\theta}}{\partial t} +
    \nabla_{\mathbf{x}}\!\cdot \mathbf{F}(\mathbf{U}_{\theta}) - \mathbf{S}(\mathbf{U}_{\theta},\mathbf{x}).
\end{equation*}

On interior collocation points $\mathcal{C}_f=\{ (\mathbf{x}^f_i,t^f_i)\}_{i=1}^{N_f}$, initial points $\mathcal{C}_0=\{\mathbf{x}^0_i\}_{i=1}^{N_0}$, and boundary points $\mathcal{C}_b=\{(\mathbf{x}^b_i,t^b_i)\}_{i=1}^{N_b}$, the standard objective is
\begin{equation*}
\mathcal{L}_{\mathrm{PINN}}
= \underbrace{\frac{1}{N_f}\sum_{i=1}^{N_f}
\big\|\mathbf{R}^{(i)}_\theta\big\|_2^2}_{\mathcal{L}_{\mathrm{PDE}}}
+ \underbrace{\frac{1}{N_0}\sum_{i=1}^{N_0}
\big\|\mathbf{q}_\theta(\mathbf{x}^0_i,0)
-\mathbf{q}_0(\mathbf{x}^0_i)\big\|_2^2}_{\mathcal{L}_{\mathrm{IC}}}
+ \underbrace{\frac{1}{N_b}\sum_{i=1}^{N_b}
\big\|\mathcal{B}[\mathbf{U}_\theta](\mathbf{x}^b_i,t^b_i)
-\mathbf{g}(\mathbf{x}^b_i,t^b_i)\big\|_2^2}_{\mathcal{L}_{\mathrm{BC}}}.
\end{equation*}
where $N_f$, $N_0$, and $N_b$ denote the numbers of interior, initial, and boundary points, respectively, and $\mathbf{R}_\theta$ has one component for each of the $m$ governing equations.

For sufficiently smooth solutions, the strong-form
residual provides a direct measure of the local
satisfaction of the governing equations, although
the optimization may still suffer from poor conditioning
and imbalance between the individual loss terms
\cite{wang2021understanding,wang2022ntk}. An additional difficulty arises
when the physical solution contains discontinuities.
A neural network with smooth activation functions cannot
represent a discontinuity exactly and can only approximate
it through a steep continuous variation over a small
spatial interval.

The appropriate treatment of a large residual therefore
depends on the local behaviour of the solution. In a
smooth region, a large residual indicates that the
current approximation does not adequately satisfy the
governing equations. At a shock, however, the pointwise differential form of the conservation law is generally undefined, and the motion of the discontinuity is governed by the corresponding jump condition. Strongly
penalizing the residual of a smooth approximation in
this region may consequently hinder the resolution of
the shock.

Consider a scalar conservation law $u_t+F(u)_x=0$ and a
smooth shock approximation $u_\varepsilon=V(\xi)$, where
$V$ is a fixed transition profile, $\xi=(x-st)/\varepsilon$,
$s$ is the shock speed, and $\varepsilon$ is the transition width.
The corresponding strong-form residual $R_\varepsilon$ satisfies
\begin{equation*}
\int_{\mathbb{R}} |R_\varepsilon|^2\,dx
=
\frac{1}{\varepsilon}
\int_{\mathbb{R}} |F'(V)-s|^2 |V'(\xi)|^2\,d\xi.
\end{equation*}
When the integral on the right is finite and nonzero, sharpening
the shock increases the squared residual norm, even at the
correct shock speed.

These considerations motivate a spatially varying weighting of the governing equation residuals, allowing their contribution to the physics loss to be reduced near discontinuities while retaining the usual strong-form enforcement in smooth regions.

To this end, we introduce SolutionNet $\mathcal{N}_{\theta}$ and an auxiliary neural network $\mathcal{A}_{\phi}$, referred to as AuxNet. While SolutionNet approximates the physical state, AuxNet determines the contribution of each governing equation to the physics loss at every collocation point. We refer to this arrangement, in which SolutionNet and AuxNet are trained jointly through one objective, as a bi-network architecture.

Existing approaches such as GA-PINNs and PINNs-WE prescribe the residual weights using solution gradients or local flow compression \cite{ferrersanchez2024gradient,liu2024discontinuity}. In the present formulation, AuxNet learns the weights from multiple local properties of the predicted solution. For a system of $m$ governing equations, the resulting
weight vector is given by
\[
    \mathbf{w}_{\phi}(\mathbf{x},t)
    =
    \left(
    w_{\phi,1}(\mathbf{x},t),\ldots,
    w_{\phi,m}(\mathbf{x},t)
    \right)^{\top}.
\]
Here, $\phi$ denotes the trainable parameters of AuxNet,
whereas $w_{\phi,r}(\mathbf{x},t)$ determines the local contribution of the $r$th residual $R_{\theta,r}$ to the physics loss. The PDE loss is then replaced by the provisional weighted form
\begin{equation*}
    \mathcal{\widetilde{L}}_{\mathrm{wPDE}} = \frac{1}{N_f} \sum_{i=1}^{N_f}
    \sum_{r=1}^{m} w_{\phi,r}^{(i)} \left( R_{\theta,r}^{(i)} \right)^2.
\end{equation*}
The governing equation and its residual remain unchanged; only their local influence on optimization becomes adaptive. The initial and boundary condition losses are retained without adaptive weighting.

An important consideration is the choice of inputs
to AuxNet. Consider two collocation points with equal
residual magnitudes, one located in a smooth region
where the solution is poorly approximated and the other
near a correctly located shock. A weighting function
depending solely on the residual magnitude would assign
the same weight to both points, although the appropriate
treatment of their residuals may differ.

For this reason, AuxNet does not receive
$\mathbf{R}_{\theta}$ or $\|\mathbf{R}_{\theta}\|_2$
as inputs. Instead, its inputs are constructed from
local properties of the predicted physical solution.
These quantities, introduced in Section \ref{subsec:indicators}, are
collected in a descriptor vector
$\boldsymbol{\Xi}_{\theta}(\mathbf{x},t)$.

\begin{figure}
    \centering
    \includegraphics[width=\textwidth]{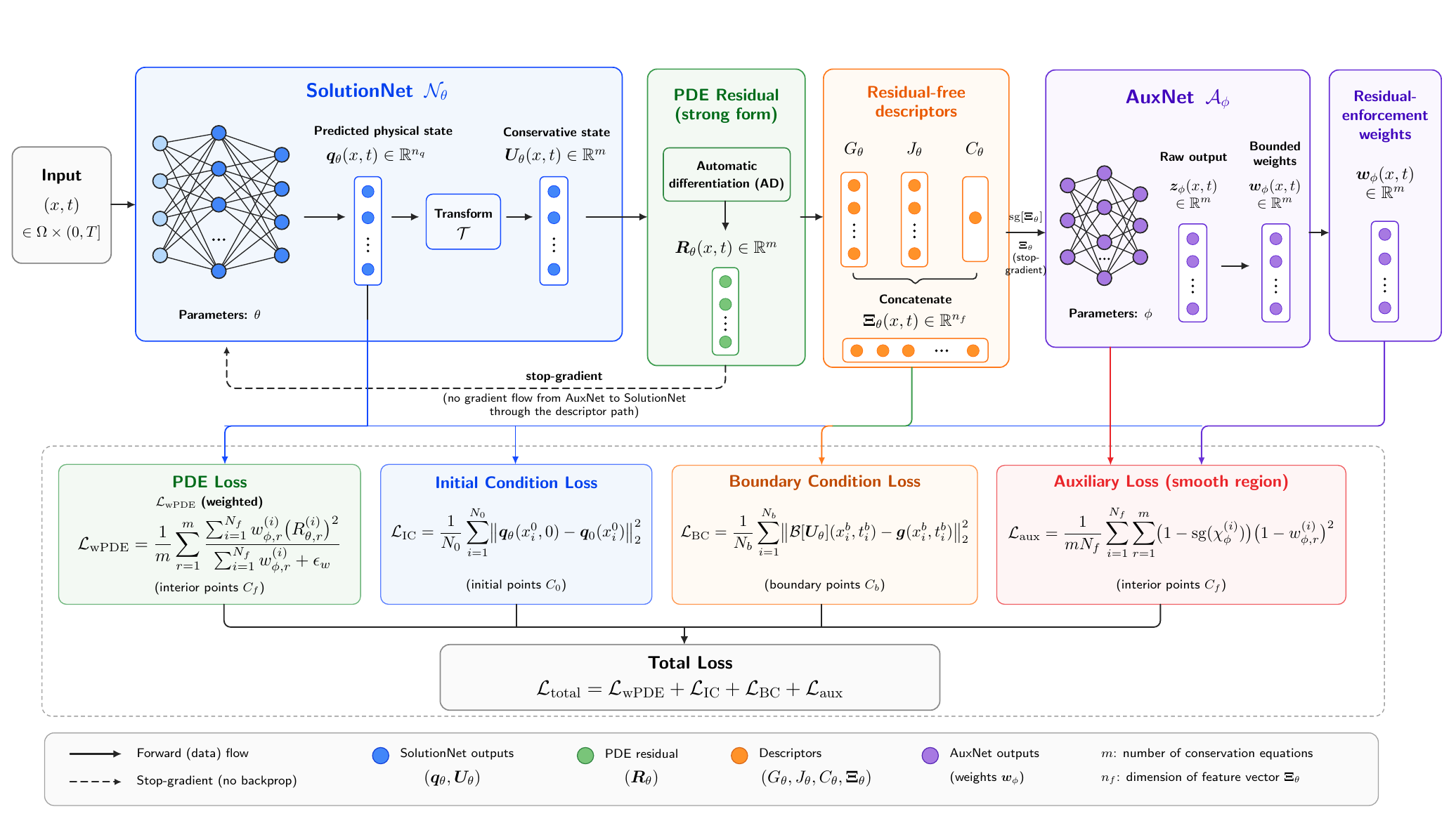}
    \caption{Architecture of BLEND-PINN. SolutionNet predicts the physical state
and provides separate pathways for evaluation of the strong-form PDE residual and construction of the descriptors $\mathbf{G}_{\theta}$, $\mathbf{J}_{\theta}$, and $C_{\theta}$. After applying the stop-gradient operation, the descriptor vector $\mathbf{\Xi}_{\theta}$ is supplied to AuxNet, which produces local equation-wise residual enforcement weights $\mathbf{w}_{\phi}$.}
\label{fig:blendpinn_architecture}
\end{figure}

The prediction of SolutionNet is used for two purposes.
First, the governing equation residuals are evaluated
from $\mathbf{U}_{\theta}$ using automatic differentiation.
Second, the descriptor vector
$\boldsymbol{\Xi}_{\theta}$ is constructed from
$\mathbf{q}_{\theta}$ and supplied to AuxNet to determine
the residual weights. The input to AuxNet is therefore
given by
\[
    \operatorname{sg}
    \big[\boldsymbol{\Xi}_{\theta}(\mathbf{x},t)\big],
\]
where $\operatorname{sg}[\cdot]$ denotes the stop-gradient operation, defined by
\[
    \operatorname{sg} [\boldsymbol{\Xi}_{\theta}]
    =\boldsymbol{\Xi}_{\theta}, \;
    \frac{\partial\operatorname{sg} [\boldsymbol{\Xi}_{\theta}]}{\partial\theta}
    =\mathbf{0}.
\]
The descriptor values are retained during the forward evaluation, while their derivatives with respect to the parameters of SolutionNet are suppressed during
backpropagation. The proposed scheme therefore separates the identification of local solution structure from the modulation of residual enforcement. The complete architecture is shown in Figure~\ref{fig:blendpinn_architecture}.
\subsection{Characterization of critical solution structure} \label{subsec:indicators}

The objective of AuxNet is to determine how strongly each
governing equation should contribute to the physics loss
at a given collocation point. Ideally, the residual weights
should remain close to unity in smooth regions, while reduced weights may be beneficial near discontinuities, where the pointwise differential form of the governing equations is no longer valid.

Identifying such regions from the predicted solution
requires particular care. A large spatial gradient may
occur near a shock or a contact discontinuity, as well
as within a steep but continuous rarefaction or a rapidly
oscillating solution. Furthermore, different physical
variables may exhibit different behaviour across the same
wave. To account for these differences, we consider three
local properties of the predicted solution, namely the
spatial gradient magnitude, the variation in the physical
state over a small neighbourhood and the local flow
compression.

Let $\mathbf{q}_{\theta}=
(q_{\theta,1},\ldots,q_{\theta,m})^{\top}$
denote the primitive variables predicted by SolutionNet.
For the $r$th component, we first evaluate the magnitude
of its spatial gradient,
\[
    g_{\theta,r}(\mathbf{x},t) =\left\|
    \nabla_{\mathbf{x}}q_{\theta,r}(\mathbf{x},t)
    \right\|_2, \; r=1,\ldots,m.
\]
Since the physical variables may differ considerably in
magnitude, their gradients are normalized
individually using the corresponding mean gradient over
the collocation points,
\[
    \left\langle g_{\theta,r}\right\rangle_{\mathcal{C}_f}=
    \frac{1}{N_f} \sum_{i=1}^{N_f} g_{\theta,r}(\mathbf{x}_i^f,t_i^f).
\]
The normalized gradient descriptor is then defined as
\[
    G_{\theta,r} = \frac{g_{\theta,r}} {g_{\theta,r}
    +\left\langle g_{\theta,r}\right\rangle_{\mathcal{C}_f} +\varepsilon_G},
    \;\;0\leq G_{\theta,r}<1,
\]
where $\varepsilon_G>0$ prevents division by zero. Under the rescaling
$q_{\theta,r}\mapsto a q_{\theta,r}$, both the local and mean gradients
scale by $|a|$, yielding
\[
G_{\theta,r}^{(a)}
=\frac{g_{\theta,r}}
{g_{\theta,r}+\langle g_{\theta,r}\rangle_{\mathcal{C}_f}
+\varepsilon_G/|a|}.
\]
Thus, the descriptor is approximately invariant under multiplicative
rescaling when the stabilization term is negligible. Furthermore,
the bounded and monotonically increasing mapping $s\mapsto s/(1+s)$
preserves the ordering of relative gradient magnitudes. This allows
$G_{\theta,r}$ to characterize local steepness independently of the
absolute magnitude of the gradient, up to the stabilization term.

However, pointwise gradients may not capture sharp transitions occurring
between neighbouring collocation points. To account for variations over
a finite spatial interval, we additionally evaluate the predicted
solution on both sides of each collocation point,
\[
    q_{\theta,r}^{j,\pm} = q_{\theta,r}(\mathbf{x}\pm\delta\mathbf{e}_j,t),
    \; j=1,\ldots,d,
\]
where $\mathbf{e}_j$ denotes the unit vector along
the $j$th spatial direction and $\delta>0$ is the
probe spacing. The corresponding local variation
descriptor is defined as
\[
    J_{\theta,r}
    =
    \max_{1\leq j\leq d}
    \frac{
    \left|q_{\theta,r}^{j,+}
    -q_{\theta,r}^{j,-}\right|}
    {\left|q_{\theta,r}^{j,+}\right|
    +\left|q_{\theta,r}^{j,-}\right|
    +\varepsilon_J},
    \;\;
    0\leq J_{\theta,r}<1,
\]
where $\varepsilon_J>0$ prevents division by zero.
The maximum is taken over the spatial directions
to retain the largest relative variation among
the neighbouring states.

For a sufficiently smooth solution, Taylor expansion gives
\[
q_{\theta,r}^{j,+}-q_{\theta,r}^{j,-}
=2\delta\,\partial_{x_j}q_{\theta,r}
+\mathcal{O}(\delta^3).
\]
When the probes lie on opposite sides of a sharp discontinuity,
their difference instead approximates the jump between the neighbouring
states. Thus, unlike $G_{\theta,r}$, which measures pointwise steepness,
$J_{\theta,r}$ captures relative state variation over a finite spatial
interval. Its normalization ensures boundedness by the triangle inequality.

Since both $G_{\theta,r}$ and $J_{\theta,r}$ involve
absolute magnitudes, they do not distinguish between
compression and expansion. For instance, the velocity
fields $u(x)=ax$ and $u(x)=-ax$, with $a>0$, yield
identical gradient and local variation descriptors,
although the former represents expansion and the latter
compression. To distinguish between these behaviours,
we consider the negative part of the velocity divergence
and define the normalized compression descriptor as
\[
    D_{\theta}
    =\max\left(0,-\nabla_{\mathbf{x}}\cdot
    \mathbf{v}_{\theta}\right),
    \;
    C_{\theta}=\frac{D_{\theta}}{1+D_{\theta}},
    \; \; 0\leq C_{\theta}<1.
\]
Here, $C_\theta$ vanishes in expansive regions and increases with the strength of local compression, which helps to distinguish shocks from rarefaction waves. It is a saturating form of the compression measure used in PINNs-WE \cite{liu2024discontinuity}, whose prescribed weight $1/(1+2k_1D_\theta)$ equals $1-C_\theta$ for $k_1=\tfrac12$.

The physical motivation for this descriptor follows from the conservation
of mass, which, for positive density, gives
\[
\frac{D\log\rho}{Dt}
=-\nabla_{\mathbf{x}}\cdot\mathbf{v}.
\]
Hence, negative velocity divergence directly measures the local relative
rate of compression experienced by a fluid particle.

The three descriptors respond to different aspects of
the local solution behaviour. A compressive shock may
produce large spatial gradients, substantial differences
between neighbouring states and a negative velocity
divergence. Across a contact discontinuity in the Euler
equations, the density may change sharply while the
pressure and velocity remain continuous.
Consequently, the density gradient and local variation
descriptors may be large even in the absence of
significant flow compression. A rarefaction, on the
other hand, may exhibit appreciable spatial gradients
while the compression descriptor remains zero.

The three descriptors therefore provide complementary differential,
finite-scale and physical information about the predicted solution.
Their bounded normalizations provide inputs of comparable magnitude
to AuxNet, which learns how these quantities should influence the
enforcement of individual governing equations without prescribing
a fixed weighting function. The behaviour of the descriptors is illustrated for the dam-break and Shu--Osher problems in Sections~\ref{sec:swe_dam_break_mechanism} and~\ref{sec:descriptor_ablation}.

The complete feature vector is
\begin{equation*}
    \mathbf{\Xi}_{\theta} =
    \left[
        G_{\theta,1},\ldots,G_{\theta,m},
        J_{\theta,1},\ldots,J_{\theta,m},
        C_{\theta}
    \right]^{\mathsf T},
\end{equation*}
where $C_{\theta}$ is omitted for problems without an identified velocity field.

\subsection{AuxNet and normalized adaptive physics loss} \label{subsec:adaptive_loss}
At each collocation point $(\mathbf{x},t)$, the descriptor
vector $\boldsymbol{\Xi}_{\theta}(\mathbf{x},t)$ is supplied
to AuxNet after applying the stop-gradient operation
described in Section \ref{subsec:pinn_to_adaptive}. The corresponding output is
given by
\[
    \mathbf{z}_{\phi}(\mathbf{x},t)= \mathcal{A}_{\phi}
    \left( \operatorname{sg} [\boldsymbol{\Xi}_{\theta}(\mathbf{x},t)] \right),
    \; \mathbf{z}_{\phi}(\mathbf{x},t)\in\mathbb{R}^{m},
\]
where each component $z_{\phi,r}$ corresponds to the $r$th governing equation.

To restrict the residual weights to a prescribed interval, each output of AuxNet is transformed using a sigmoid function,
\begin{equation}
    w_{\phi,r}(\mathbf{x},t) = w_{\min}+(1-w_{\min}) \sigma\big(z_{\phi,r}(\mathbf{x},t)\big), \; r=1,\ldots,m,   \label{eq:residual_weights}
\end{equation}
where $\sigma(z)=(1+e^{-z})^{-1}$ and $0<w_{\min}<1$. Since $0<\sigma(z)<1$, the resulting weights satisfy
\[
    w_{\min}<w_{\phi,r}(\mathbf{x},t)<1.
\]
The parameter $w_{\min}$ determines the minimum
permitted residual weight and is set to $0.04$ in
the numerical experiments unless stated otherwise.
The sensitivity of the numerical solution to this
choice is examined in Section \ref{sec:swe_dam_break_mechanism}.

A smaller value of $w_{\phi,r}$ reduces the contribution
of the $r$th residual relative to points with larger
weights. Since the weights are determined separately
for each governing equation, the mass, momentum and
energy residuals, for example, may receive different
weights at the same collocation point.

The residual weights are recomputed at every training
iteration from the current prediction of SolutionNet.
As discussed in Section \ref{subsec:pinn_to_adaptive}, the stop-gradient operation
ensures that these weights are treated as fixed when
computing the parameter updates for SolutionNet, while
remaining trainable through the parameters of AuxNet.

To normalize the contribution of the residuals, we
first define the normalized weights separately for
each governing equation as
\[
    \widehat{w}_{\phi,r}^{(i)} = \frac{w_{\phi,r}^{(i)}}
    {\displaystyle \sum_{j=1}^{N_f}w_{\phi,r}^{(j)} +\varepsilon_w},
    \;\; i=1,\ldots,N_f,
\]
where $\varepsilon_w>0$ is a small numerical stabilization parameter. The normalized weighted physics loss is then given by
\begin{equation}
    \mathcal{L}_{\mathrm{wPDE}} = \frac{1}{m} \sum_{r=1}^{m} \sum_{i=1}^{N_f}
    \widehat{w}_{\phi,r}^{(i)} \left(R_{\theta,r}^{(i)}\right)^2.
    \label{eq:weighted_pde_loss}
\end{equation}
For convenience, we denote the normalized residual contribution
of the $r$th governing equation by
\begin{equation*}
\mathcal{L}_r =
\sum_{i=1}^{N_f}
\widehat{w}_{\phi,r}^{(i)}
(R_{\theta,r}^{(i)})^2.
\end{equation*}

For each governing equation, the inner sum is a weighted space-time average of the squared residual over the interior collocation points, and the factor $1/m$ averages these contributions over the governing equations. Normalizing the weights by their sum removes the incentive for AuxNet to reduce the physics loss simply by decreasing all the weights associated with a governing equation. For example, consider two collocation points with squared residuals $1$ and $9$. Assigning equal weights of unity gives a weighted average of $5$. Reducing both weights to $0.1$ leaves this average unchanged when $\varepsilon_w=0$, whereas the corresponding unnormalized loss decreases by a factor of ten without any change in the predicted solution.

More generally, for $\varepsilon_w=0$, the normalized weights are invariant under the common rescaling
\[
    w_{\phi,r}^{(i)} \longmapsto c_r w_{\phi,r}^{(i)}\,, \; c_r>0.
\]
For the value $\varepsilon_w=10^{-6}$ used in this work, the effect of this rescaling is negligible provided that $\sum_{i=1}^{N_f}w_{\phi,r}^{(i)}\gg\varepsilon_w$. The factor $1/m$ also controls the scale of the physics loss relative to the initial, boundary, and auxiliary losses.

To discourage unnecessary attenuation of the governing
equation residuals in regions of small solution
variation, we introduce an aggregate descriptor
\[
    \chi_{\theta}
    =
    \|\boldsymbol{\Xi}_{\theta}\|_{\infty}
    =
    \max\left\{
    G_{\theta,1},\ldots,G_{\theta,m},
    J_{\theta,1},\ldots,J_{\theta,m},C_{\theta}
    \right\},
    \; 0\leq\chi_{\theta}<1,
\]
where $C_{\theta}$ is omitted when a velocity field
is not available. The use of the maximum ensures
that a large variation in any one of the physical
variables is retained, even when the remaining
descriptors are small. A value of $\chi_{\theta}$
close to zero indicates that all the selected
descriptors are small. It provides a local measure
of the detected solution variation without requiring
a prescribed threshold for classifying discontinuities.
To keep the weights close to unity where this measure is small, we introduce the auxiliary loss
\begin{equation}
    \mathcal{L}_{\mathrm{aux}} = \frac{1}{mN_f} \sum_{i=1}^{N_f} \sum_{r=1}^{m}
    \left(1- \operatorname{sg} [\chi_{\theta}^{(i)}] \right)
    \left( 1-w_{\phi,r}^{(i)} \right)^2. \label{eq:auxiliary_regularization}
\end{equation}
When $\chi_\theta\approx0$, Eq.~\eqref{eq:auxiliary_regularization} drives $w_{\phi,r}$ towards unity. As the descriptors increase, this constraint is relaxed, and AuxNet can redistribute the residual enforcement.

Combining the normalized weighted physics loss with
the initial, boundary and auxiliary losses, the total
training objective is given by
\begin{equation}
\begin{aligned}
    \mathcal{L}_{\mathrm{total}}(\theta,\phi)
    ={}&
    \mathcal{L}_{\mathrm{wPDE}}(\theta,\phi)
    +\mathcal{L}_{\mathrm{IC}}(\theta)
    +\mathcal{L}_{\mathrm{BC}}(\theta)
    +\mathcal{L}_{\mathrm{aux}}(\theta,\phi).
\end{aligned}
\label{eq:total_loss}
\end{equation}
All four loss components are assigned unit coefficients.
The parameters $\theta$ and $\phi$ correspond to
SolutionNet and AuxNet, respectively. The initial and
boundary condition losses depend only on the parameters
of SolutionNet. Although the auxiliary loss is evaluated
using descriptors obtained from the current solution,
the stop-gradient operation prevents it from directly
contributing to the parameter updates of SolutionNet.

For fixed $\theta$, treating the residual weights as independent
variables gives
\begin{equation*}
\frac{\partial \mathcal{L}_r}
{\partial w_{\phi,r}^{(i)}}
=
\frac{(R_{\theta,r}^{(i)})^2-\mathcal{L}_r}
{\sum_{j=1}^{N_f}w_{\phi,r}^{(j)}+\varepsilon_w}.
\end{equation*}
The physics loss therefore favours reducing weights where the
squared residual exceeds its normalized average, while the auxiliary
loss discourages such attenuation in regions of small solution variation.

\subsection{Joint optimization} \label{subsec:joint_training}
SolutionNet and AuxNet are trained jointly through
\begin{equation*}
    (\theta^{*},\phi^{*}) = \arg\min_{\theta,\phi} \mathcal{L}_{\mathrm{total}}(\theta,\phi).
\end{equation*}
At each iteration, SolutionNet predicts the current physical state. The same prediction is then used to evaluate the strong-form PDE residual and the descriptors. After detachment, the descriptors are passed through AuxNet to obtain the equation-wise residual weights. The weighted PDE loss, together with the initial, boundary, and auxiliary losses, forms a single objective from which both parameter sets are updated. The complete procedure is summarized in Algorithm~\ref{alg:blendpinn}.
\begin{algorithm}
\caption{Joint training of SolutionNet and AuxNet}
\label{alg:blendpinn}
\begin{algorithmic}[1]

\Require SolutionNet $\mathcal{N}_{\theta}$,
AuxNet $\mathcal{A}_{\phi}$,
governing equations, initial data, and boundary conditions

\State Sample
    $\mathcal{C}_f$, $\mathcal{C}_0$, and $\mathcal{C}_b$

\For{$n=1,\ldots,N_{\mathrm{epoch}}$}

    \State Predict
    $\mathbf{q}_{\theta}$ and construct
    $\mathbf{U}_{\theta}
    =\mathcal{T}(\mathbf{q}_{\theta})$

    \State Evaluate
    $\mathbf{R}_{\theta}$ by automatic differentiation

    \State Construct
    $\mathbf{G}_{\theta}$,
    $\mathbf{J}_{\theta}$, and
    $C_{\theta}$ when applicable

    \State Assemble the residual-free descriptor
    $\mathbf{\Xi}_{\theta}$

    \State Evaluate
    $\mathbf{z}_{\phi}
    =
    \mathcal{A}_{\phi}
    (\operatorname{sg}[\mathbf{\Xi}_{\theta}])$

    \State Construct the bounded residual enforcement weights
    $\mathbf{w}_{\phi}$

    \State Evaluate
    $\mathcal{L}_{\mathrm{wPDE}}$,
    $\mathcal{L}_{\mathrm{IC}}$,
    $\mathcal{L}_{\mathrm{BC}}$, and
    $\mathcal{L}_{\mathrm{aux}}$

    \State Form $\mathcal{L}_{\mathrm{total}}$ and update
    $\theta$ and $\phi$

\EndFor

\State \Return
$\mathbf{U}_{\theta^{*}}(\mathbf{x},t)$ and
$\mathbf{w}_{\phi^{*}}(\mathbf{x},t)$

\end{algorithmic}
\end{algorithm}

\subsection{Implementation details} \label{subsec:implementation}

Unless stated otherwise, the numerical experiments use the common architecture and training configuration summarized in Table~\ref{tab:default_architecture}. SolutionNet approximates the physical state, with its output dimension determined by the variables of the corresponding problem, while AuxNet maps the descriptor vector   $\bm{\Xi}_{\theta}$ to a residual enforcement weight for each governing equation. Both networks are trained jointly. Benchmark-specific deviations from the default configuration are stated in the corresponding numerical subsections.

\begin{table}[H]
\centering
\caption{Default architecture and training configuration of the proposed scheme.}
\label{tab:default_architecture}

\setlength{\tabcolsep}{8pt}
\renewcommand{\arraystretch}{1.12}

\begin{tabularx}{\linewidth}{
@{}
p{0.28\linewidth} X
@{\hspace{0.6cm}}
p{0.25\linewidth} X
@{}
}
\toprule
\multicolumn{2}{c}{\textbf{Network architecture}}
&
\multicolumn{2}{c}{\textbf{Training configuration}}
\\
\cmidrule(r){1-2}\cmidrule(l){3-4}

Parameter & Value & Parameter & Value \\
\midrule

SolutionNet layers & $4$ & Optimizer & Adam \\
SolutionNet width & $128$ & Initial learning rate & $10^{-3}$ \\
SolutionNet layer activation & $\tanh$ & Learning-rate schedule & Constant \\
AuxNet layers & $3$ & Iterations & $25000$ \\
AuxNet width & $32$ & Batch size & Full batch \\
AuxNet layer activation & $\tanh$ & Interior points $N_f$ & $12000$ \\
Weight initialization & Glorot uniform & Initial points $N_0$ & $1200$ \\
$\epsilon_G,\epsilon_J,\epsilon_w$ & $10^{-6}$ & Boundary points $N_b$ & $500$ per boundary \\
$w_{\min}$ & $0.04$ & Random seed & $1234$ \\
Probe spacing $\delta$ & $10^{-2}$ & Precision & float32 \\

\bottomrule
\end{tabularx}

\vspace{2pt}

{\footnotesize Output layers of both SolutionNet and AuxNet are
linear; $\tanh$
activation above refers to hidden layers only.}

\end{table}
\subsection{Reproducibility and computational setup}
\label{subsec:Reproducibility and computational setup}
The numerical implementation was developed in Python 3.10.19 using JAX 0.6.2, jaxlib 0.6.2, Haiku 0.0.16, and Optax 0.2.8. All neural network derivatives required for the governing equations were evaluated using automatic differentiation in JAX, and the optimization steps were accelerated using just-in-time (JIT) compilation. All computations used \texttt{float32} precision and were performed on an Apple MacBook Pro running macOS 26.3 and equipped with an Apple M4 Pro chip with a 12-core CPU. All JAX computations were executed on the CPU.
% The code used in this study is hosted in a private repository (\url{https://github.com/AnjuBedwal1998/BLEND-PINNs}). Access will be granted by the author upon request.

Unless otherwise stated, a fixed pseudo-random seed of $1234$ was used for network initialization and generation of the training points. The interior, initial, and boundary collocation sets were sampled independently from uniform distributions over their respective domains and were kept fixed throughout training. All remaining default settings are listed in Table~\ref{tab:default_architecture}. Reported errors correspond to a single training run.

The accuracy of a predicted quantity $q_{\theta}$ is
assessed using the relative $L_2$ error,
\begin{equation}
    E_{L_2}(q)
    =
    \left(
    \frac{
        \displaystyle\sum_{i=1}^{N_{\mathrm{test}}}
        \left(q_{\theta,i}-q_i^{\mathrm{ref}}\right)^2
    }{
        \displaystyle\sum_{i=1}^{N_{\mathrm{test}}}
        \left(q_i^{\mathrm{ref}}\right)^2
    }
    \right)^{1/2},
    \label{eq:relative_error}
\end{equation}
where $N_{\mathrm{test}}$ denotes the number of
evaluation points and $q_i^{\mathrm{ref}}$ is the
corresponding analytical or numerical reference value.
The predicted and reference solutions are evaluated
at the same spatial locations and time instances.
The evaluation grids and reference solutions are
specified for the individual numerical experiments.
\section{Numerical Benchmarks}
\label{sec:numerical}
We evaluate the proposed method on a series of one- and
two-dimensional hyperbolic conservation and balance laws.
The shallow water equations are first considered to examine
the behaviour of the learned residual weights across a
rarefaction wave and a hydraulic jump. The influence of
adaptive weighting is investigated through an ablation
study, followed by a sensitivity analysis of the minimum
residual weight, probe spacing and number of interior
collocation points. A variable bottom topography is then
introduced to examine the effect of a spatially varying
source term.

The remaining experiments consider the two-dimensional
inviscid Burgers equation and the compressible Euler
equations. These problems introduce curved discontinuities,
contact discontinuities, oscillatory solutions and
interacting shock waves. The numerical predictions are
compared with analytical solutions wherever available
and with high-resolution numerical reference solutions
otherwise. The accuracy is assessed using the relative
$L_2$ error defined in Section \ref{subsec:Reproducibility and computational setup}.

\subsection{Shallow water equations} \label{sec:shallow_water_problems}
We first consider the one-dimensional shallow water equations, which describe the evolution of the water
depth and depth-averaged velocity under the influence
of gravity \cite{bar1995water,toro2001shock,leveque2002finite}. They provide a compact hyperbolic system whose solutions contain rarefactions, hydraulic jumps, and source-driven wave interactions. Over a stationary bottom topography $b(x)$, the
governing equations are written in conservative form as
\begin{equation}
    \frac{\partial \mathbf{U}}{\partial t} + \frac{\partial \mathbf{F}(\mathbf{U})}{\partial x} = \mathbf{S}(\mathbf{U},x), \; \mathbf{U}
    =\begin{bmatrix}
        h\\ hu
    \end{bmatrix}, \;
    \mathbf{F}(\mathbf{U}) =
    \begin{bmatrix}
        hu\\[1mm]
        hu^2+\frac{1}{2}gh^2
    \end{bmatrix}, \;
    \mathbf{S} =
    \begin{bmatrix}
        0\\ -gh\,b_x
    \end{bmatrix}. \label{eq:swe_general}
\end{equation}
Here $h>0$ is the water depth, $u$ is the depth-averaged velocity, $g$ is the gravitational acceleration, and the free surface elevation is $\eta=h+b$. For a horizontal bed, $b_x=0$ and Eq.~\eqref{eq:swe_general} reduces to the homogeneous shallow water system.

We consider two configurations of the dam-break
problem. The first involves a horizontal bed and
admits an exact Riemann solution, allowing a direct
assessment of the predicted solution and the learned
residual weights. The second involves a spatially
varying bottom topography, for which the momentum
equation contains a nonzero source term.
\subsubsection{Dam-break problem} \label{sec:swe_dam_break}

We first consider the classical dam-break Riemann problem on $(x,t)\in[-0.5,0.5]\times[0,0.2]$ with $g=1$ (dimensionless units). Initially, two quiescent water columns of
different depths are separated at $x=0$,
\begin{equation}
    (h,u)(x,0) =
    \begin{cases}
        (2,0), & x<0,\\[1mm]
        (1,0), & x\geq0.
    \end{cases} \label{eq:swe_dam_break_ic}
\end{equation}
Removing the barrier generates a left-propagating rarefaction and a right-propagating hydraulic jump, separated by an intermediate state. At $t=0.2$, neither wave has reached the computational boundaries. Hence, the flow near $x=-0.5$ and $x=0.5$ remains in the original undisturbed left and right states, respectively.
\begin{figure}[H]
    \centering
    \includegraphics[width=\textwidth]{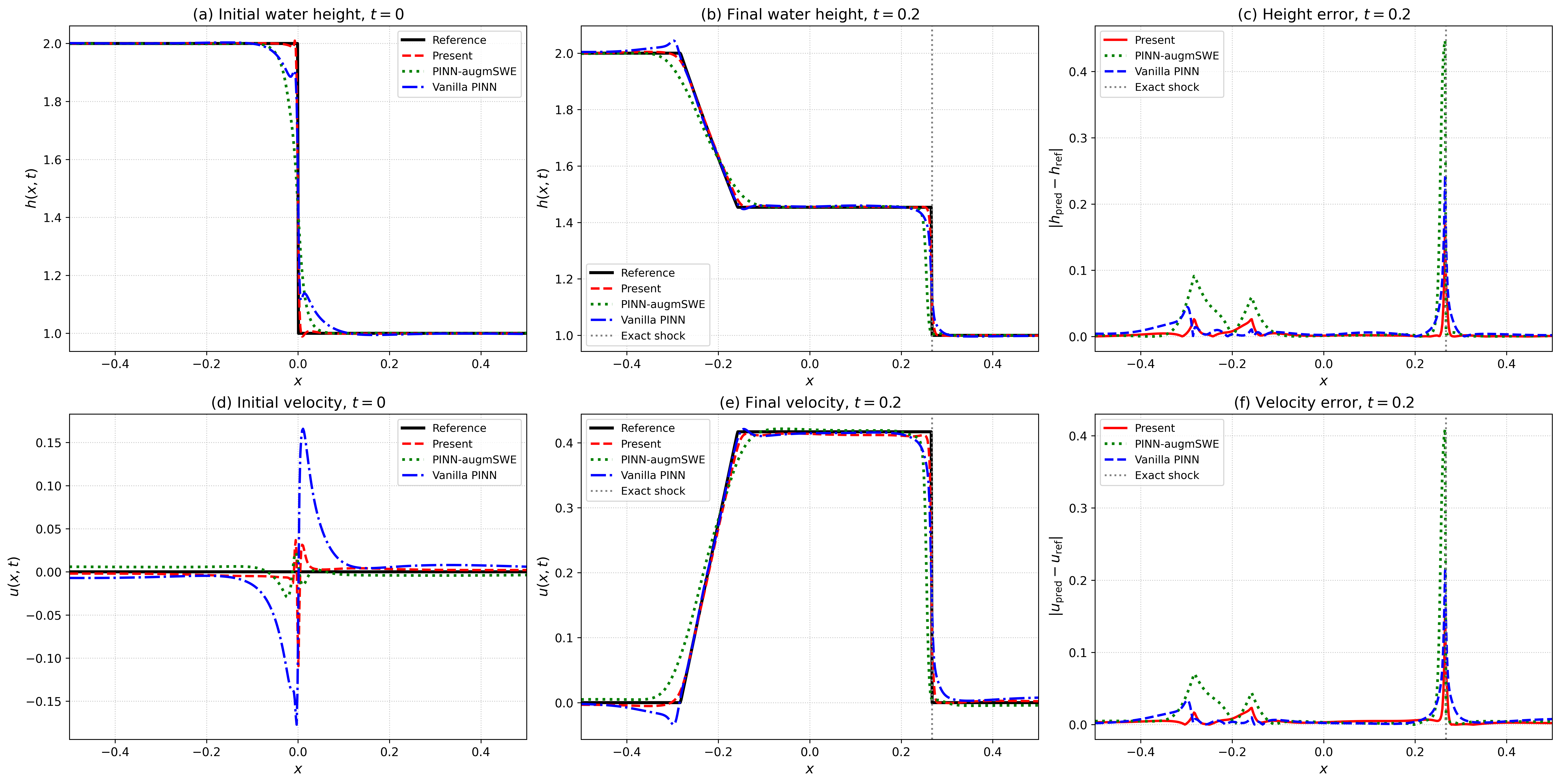}
    \caption{Dam-break problem defined by Eq.~\eqref{eq:swe_dam_break_ic}: comparison of the proposed scheme (labelled ``Present'' in this and subsequent figures) with the exact Riemann solution~\cite{stoker1957water,toro2001shock}, PINN-augmSWE \cite{dazzi2024physics} and vanilla PINN at $t=0.2$ for water depth $h$ and velocity $u$.} \label{fig:dam-break}
\end{figure}
Figure~\ref{fig:dam-break} compares the predictions of the proposed scheme with the exact Riemann solution
\cite{stoker1957water,toro2001shock}, PINN-augmSWE \cite{dazzi2024physics} and vanilla PINN at $t=0.2$. All methods use the default hyperparameters listed in Table~\ref{tab:default_architecture}. The exact
solution consists of a rarefaction wave extending
approximately from $x=-0.283$ to $x=-0.158$, followed
by an intermediate state with water depth
$h_*\approx1.454$ and velocity $u_*\approx0.417$.
The hydraulic jump is located at $x\approx0.267$.

The predicted water depth and velocity closely follow
the reference profiles across the rarefaction and
the intermediate region. Small deviations are visible
near the edges of the rarefaction and across the
hydraulic jump, where the network approximates the
discontinuity through a narrow continuous transition.
The corresponding relative $L_2$ errors are
$8.64\times10^{-3}$ for the water depth and
$4.39\times10^{-2}$ for the velocity.
\subsubsection{Mechanism and sensitivity analysis}
\label{sec:swe_dam_break_mechanism}

The dam-break problem is used to
examine the role of the solution descriptors introduced
in Section \ref{subsec:indicators}.  Both the rarefaction wave and the hydraulic jump involve spatial variations in water depth and velocity. However, the velocity increases across the
rarefaction and decreases across the hydraulic jump.
The two regions therefore differ in the sign of the
velocity gradient, although both may exhibit appreciable
gradient magnitudes.

We examine the spatial distributions of the individual
descriptors and the corresponding residual weights to
assess how the proposed method responds to these two
wave structures.

\begin{figure}[H]
    \centering
    \includegraphics[width=0.9\textwidth]{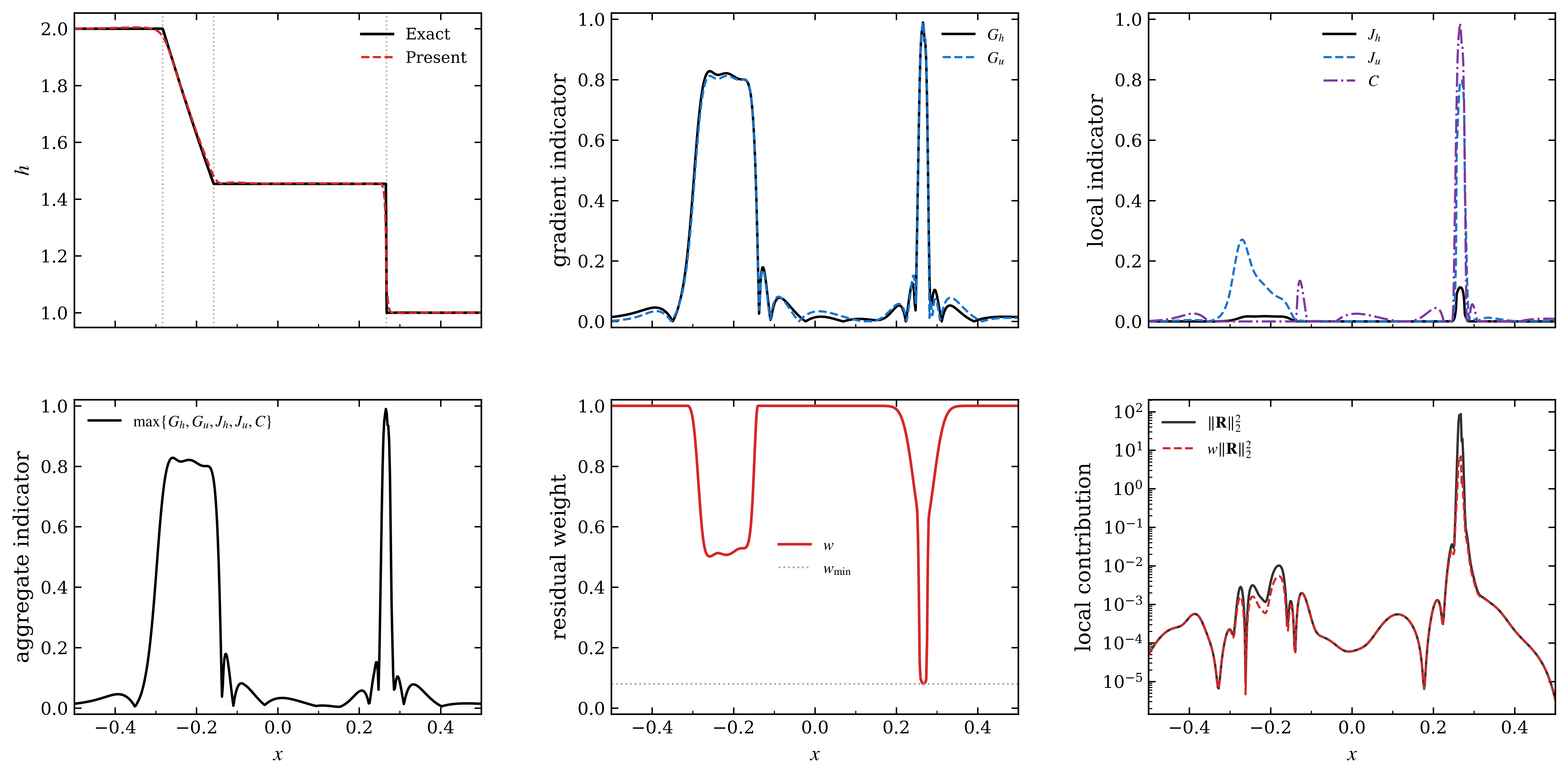}
    \caption{Diagnostics of the proposed scheme for the dam-break problem at $t=0.2$: (a) water depth and wave structure; (b) normalized gradient descriptors $G_h$ and $G_u$; (c) symmetric local variation descriptors $J_h$ and $J_u$, together with the compression descriptor $C$; (d) aggregate descriptor $\chi=\max\{G_h,G_u,J_h,J_u,C\}$; (e) residual enforcement weight produced by AuxNet; and (f) local strong-form residual contribution before and after adaptive weighting.}
    \label{fig:dam_break_mechanism}
\end{figure}

Figure \ref{fig:dam_break_mechanism} presents the
spatial distributions of the solution descriptors,
the learned residual weight and the local residual
contribution at $t=0.2$. The normalized gradient
descriptors $G_h$ and $G_u$ attain values of
approximately $0.8$ within the rarefaction and
approach unity near the hydraulic jump. Thus, both
wave structures produce a substantial response in
the gradient descriptors.

The compression descriptor $C$, however, exhibits
its dominant peak near the hydraulic jump, where
the velocity decreases sharply. Its contribution
within the rarefaction is comparatively small.
The local variation descriptors $J_h$ and $J_u$
also respond to changes in the neighbouring states,
with a particularly strong response in $J_u$ near
regions where the velocity approaches zero.

The learned residual weight remains close to unity
over most of the constant states and decreases to
approximately $0.5$ within the rarefaction. A more
pronounced reduction occurs near the hydraulic jump.
These results indicate that the learned weighting
varies continuously with the local solution properties.
The reduction within the rarefaction also shows that
the weighting is sensitive to steep continuous
variations as well as discontinuities.

The corresponding weighted and unweighted residual
contributions remain comparable over much of the
domain. The largest reduction is observed near the
hydraulic jump, although a pronounced residual peak
remains in this region.
Table~\ref{tab:wmin_sensitivity} isolates the effect of the residual weighting. Setting $w_{\min}=1$ fixes all residual weights at unity and therefore removes the spatial redistribution of the physics loss, while the remaining objective is unchanged. Under this modification, the relative $L_2$ error increases from $8.64\times10^{-3}$ to $1.80\times10^{-2}$ for $h$ and from $4.39\times10^{-2}$ to $8.03\times10^{-2}$ for $u$. Thus, in this training run, the default weight floor reduces both errors relative to unit weights.

\begin{table}[H]
\centering
\caption{Relative $L_2$ errors for selected values of the weight floor $w_{\min}$ in the dam-break problem. Setting $w_{\min}=1$ gives unit weights.}
\label{tab:wmin_sensitivity}

\setlength{\tabcolsep}{10pt}

\begin{tabular}{cccc}
\hline
$w_{\min}$ & $E_{L_2}(h)$ & $E_{L_2}(u)$ & $\overline{E}_{L_2}$ (Mean) \\
\hline
0.04 & $8.64\times10^{-3}$ & $4.39\times10^{-2}$ & $2.627\times10^{-2}$ \\
0.08 & $9.27\times10^{-3}$ & $7.42\times10^{-2}$ & $4.174\times10^{-2}$ \\
1.00 & $1.80\times10^{-2}$ & $8.03\times10^{-2}$ & $4.915\times10^{-2}$ \\
\hline
\end{tabular}
\end{table}
To assess whether the adaptive behaviour depends on a particular parameter choice, we vary the positive weight floor $w_{\min}$, the symmetric probe spacing $\delta$, and the number of interior collocation points $N_f$. These parameters control, respectively, the minimum retained strong-form enforcement, the spatial scale at which local state variation is measured, and the resolution of the physics loss. All remaining settings are held fixed within each sensitivity comparison.

\begin{figure}
    \centering
    \includegraphics[width=\textwidth]{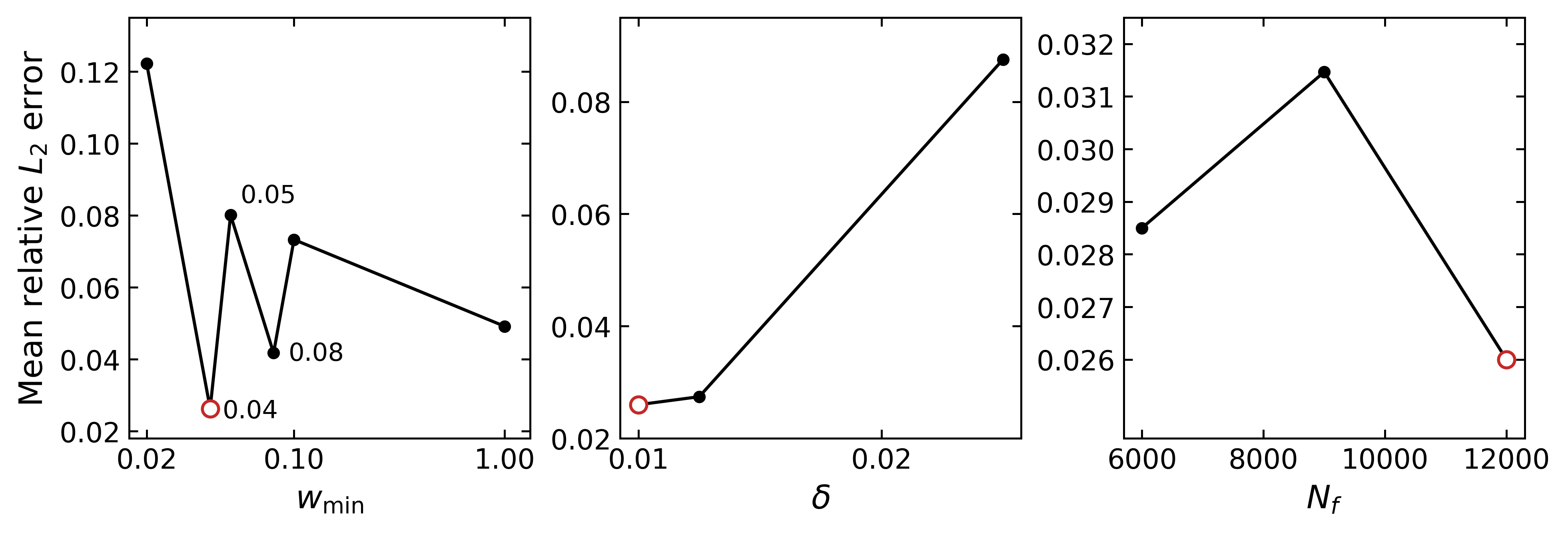}
    \caption{Sensitivity of the mean relative $L_2$ error, averaged over $h$ and $u$, to (a) the residual weight floor $w_{\min}$,
    (b) the symmetric probe spacing $\delta$, and
    (c) the number of interior collocation points $N_f$.
    }
    \label{fig:dam_break_sensitivity}
\end{figure}

Figure~\ref{fig:dam_break_sensitivity} shows that the error depends strongly and nonmonotonically on $w_{\min}$. Among the values considered, only $w_{\min}=0.04$ and $0.08$ give a lower mean error than unit weights, whereas $w_{\min}=0.02$, $0.05$, and $0.10$ give a higher one. The benefit of the weighting for this problem is therefore sensitive to the weight floor. Since each configuration was trained once, the variation between neighbouring values may also reflect run-to-run variability.

Among the probe spacings considered, the smallest value yields the lowest error, and the largest gives a markedly higher one. Smaller spacings were not tested. The errors obtained using $6000$ and $12000$ interior collocation points are comparable, while a larger error is observed for $9000$ points.

\subsubsection{Dam-break flow over smooth bottom topography}
\label{subsec:swe_topography}

We next consider a dam-break problem over a non-flat bottom to assess the proposed scheme for a balance law with a spatially varying source term. The problem is defined in $(x,t)\in[0,1]\times[0,0.15]$ with $g=9.81$ (SI units), in contrast to the dimensionless setting of Section~\ref{sec:swe_dam_break}. The smooth bottom topography is prescribed as
\begin{equation*}
    b(x) = 0.12\exp\!\left[-200(x-0.5)^2\right], \;
    b_x(x) = -48(x-0.5)\exp\!\left[-200(x-0.5)^2\right].
\end{equation*}
Consequently, the momentum equation in Eq.~\eqref{eq:swe_general} contains the source term $-gh\,b_x$, which couples the propagating waves with the local bed
variation \cite{leveque2002finite,audusse2004fast}.

The initial condition is specified through a discontinuous free surface
elevation,
\begin{equation}
    \eta(x,0) =
    \begin{cases}
        1.00, & x<0.35,\\[1mm]
        0.75, & x\geq0.35,
    \end{cases} \;
    \quad h(x,0)=\eta(x,0)-b(x), \quad\; u(x,0)=0. \label{eq:swe_topography_ic}
\end{equation}
Transmissive boundary conditions are imposed at $x=0$ and $x=1$, approximated by
\begin{equation*}
    h_x=u_x=0 \text{ at } x=0,1.
\end{equation*}
The initial discontinuity generates propagating nonlinear waves whose interaction with the smooth bump provides a direct test of the treatment of the source term and of the spatial adaptation.

\begin{figure}[H]
    \centering
    \includegraphics[width=\textwidth]{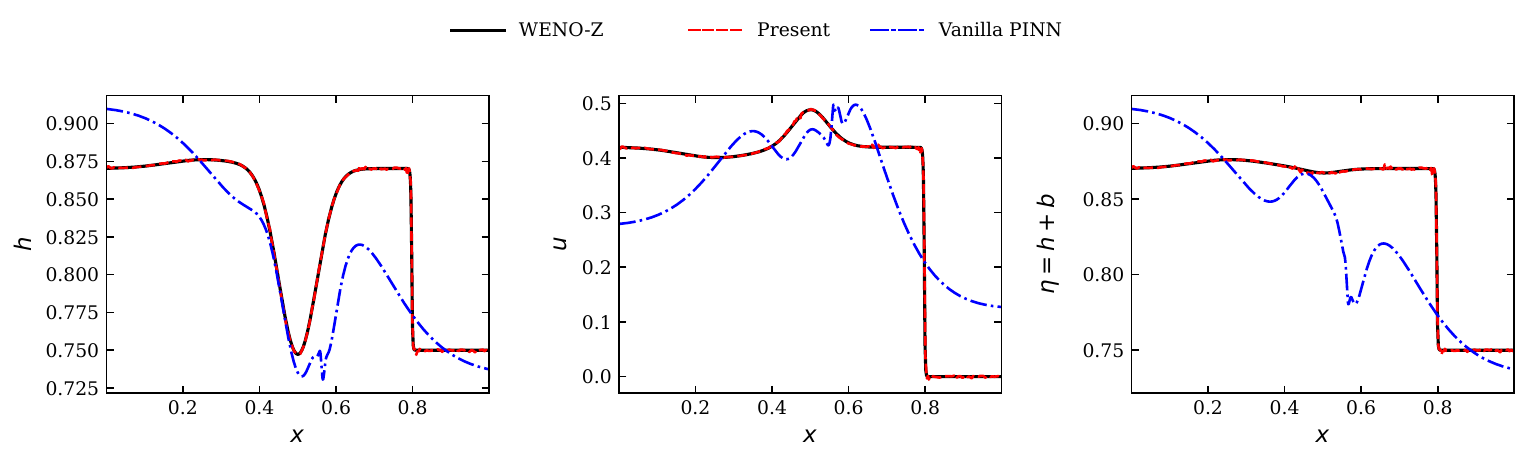}
    \caption{Dam-break flow over smooth bottom topography with initial condition (\ref{eq:swe_topography_ic}) at $t=0.15$: comparison of the proposed scheme with the numerical reference solution and vanilla PINN for water depth $h$, velocity $u$, and free surface elevation $\eta=h+b$.} \label{fig:swe_topography}
\end{figure}

Since an analytical solution is unavailable for this configuration, the predictions are compared with a numerical reference solution \cite{audusse2004fast} obtained
using WENO-Z reconstruction. The comparison is
performed for the water depth, velocity and free-surface
elevation at $t=0.15\,\mathrm{s}$.  Figure~\ref{fig:swe_topography} shows that the prediction closely follows the reference solution as the dam-break waves propagate across the non-uniform bed. In contrast to the flat-bed problem, the local variation of $b(x)$ continuously modifies the water depth and momentum through the source term. The agreement in both the free surface response and the velocity field indicates that the scheme remains accurate in the presence of a source term. At $t=0.15$, the relative $L_2$ errors in the water depth, velocity and elevation are $6.47 \times 10^{-4},  3.90 \times 10^{-3} \text{ and }  6.36 \times 10^{-4}$, respectively.

In summary, the two shallow water experiments cover a homogeneous system and a balance law with a spatially varying source. For the horizontal bed, the weighting with the default floor reduces the errors in water depth and velocity relative to unit weights. The descriptor distributions
also reveal that residual attenuation occurs within
the continuous rarefaction, although it is more
pronounced near the hydraulic jump. For the variable
bed, the predicted solution reproduces the local
variations induced by the topography, with small
oscillations remaining upstream of the jump.
\subsection{Two-dimensional scalar conservation law}

\subsubsection{Burgers equation with a circular initial discontinuity}
\label{subsec:Radially-Expanding-Shock}
To examine the proposed scheme in the presence of curved discontinuities that are not aligned with the coordinate  directions, we consider the two-dimensional inviscid Burgers equation,
\begin{equation*}
  u_t+\Big(\tfrac{u^2}{2}\Big)_x+\Big(\tfrac{u^2}{2}\Big)_y=0,
  \quad (x,y)\in[-0.6,0.8]^2,\; t\in(0,0.4],
\end{equation*}
 The initial condition is prescribed as a circular  discontinuity,
\begin{equation*}
u(x,y,0)=\begin{cases}
1, & r<0.5,\\
0, & r>0.5,
\end{cases}\quad r=\sqrt{x^{2}+y^{2}},
\end{equation*}
The circular initial front has a continuously varying normal  direction, making this problem suitable for assessing the  descriptor-based weighting in a multidimensional setting.  Introducing the rotated coordinates
\[
\sigma=\frac{x+y}{\sqrt{2}}, \; \tau=\frac{x-y}{\sqrt{2}},
\]
reduces the governing equation to
\[
u_t+\sqrt{2}u u_\sigma=0
\]
for each fixed $\tau$. For $|\tau|<r_0$, where $r_0=0.5$, let $h=\sqrt{r_0^2-\tau^2}$. The initial discontinuities  at $\sigma=-h$ and $\sigma=h$ generate a rarefaction
wave and a shock, respectively. The analytical solution  for $t>0$ is given by
\[
u(\sigma,\tau,t)=
\begin{cases}
\displaystyle\min\left\{1,\frac{\sigma+h}{\sqrt{2}t}\right\},
& -h<\sigma<\sigma_s(t),\\
0, & \text{otherwise},
\end{cases}
\]
where the shock position is
\[
\sigma_s(t)=
\begin{cases}
h+\dfrac{t}{\sqrt{2}}, & t\leq 2\sqrt{2}h,\\[4pt]
-h+2\sqrt{\sqrt{2}ht}, & t>2\sqrt{2}h.
\end{cases}
\]
\begin{figure}
    \centering
    \includegraphics[width=\textwidth]
    {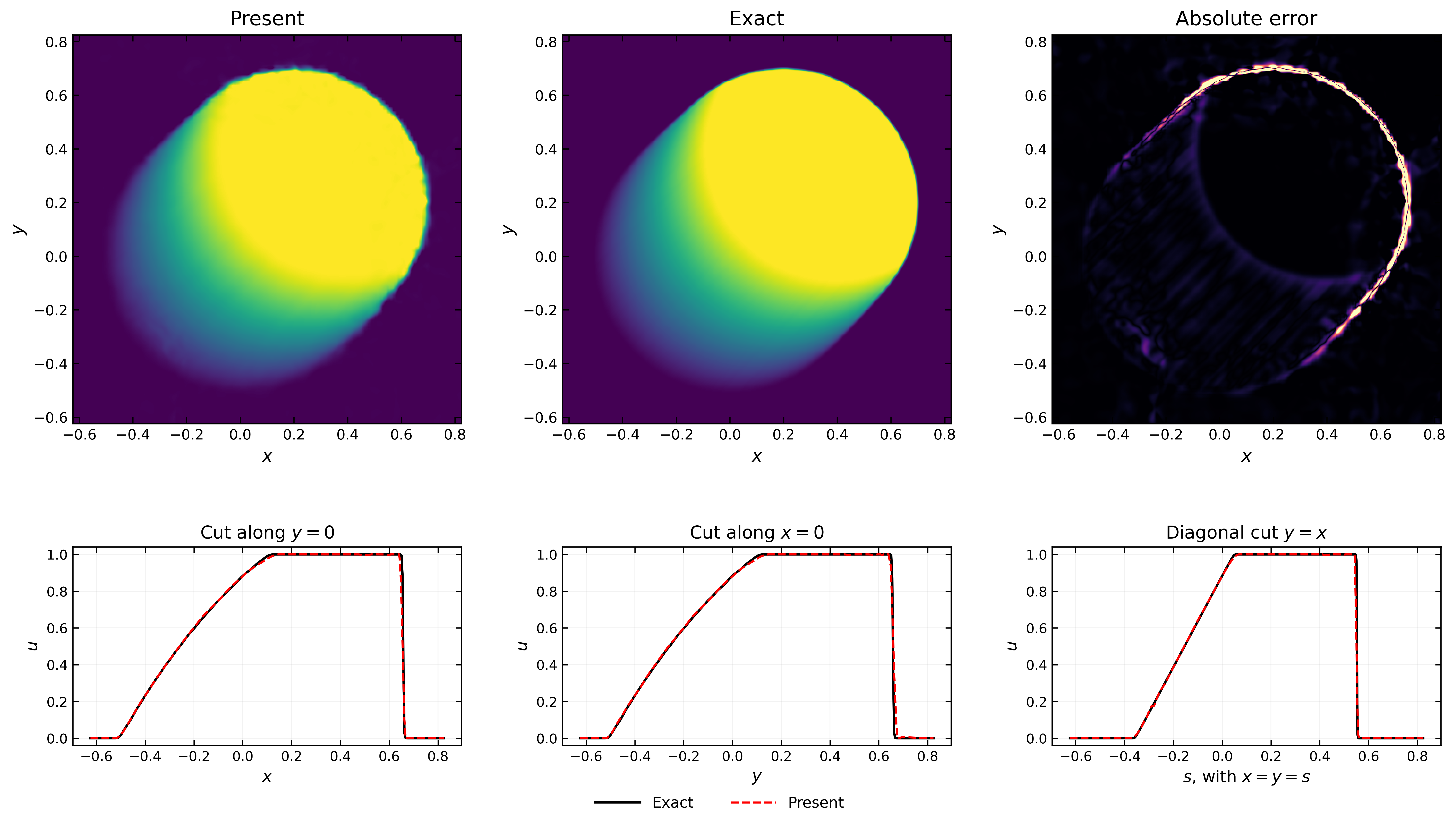}
    \caption{Burgers equation with a circular initial discontinuity at $t=0.4$: comparison of the proposed scheme with the exact solution. Panels (a)--(c) show the exact solution, the prediction, and the pointwise absolute error, respectively, while panels (d)--(f) compare one-dimensional profiles along $y=0$, $x=0$, and $y=x$.}
    \label{2dradial}
\end{figure}
Figure~\ref{2dradial} shows that the prediction captures the curved shock and the trailing rarefaction and confines the dominant error to a narrow neighbourhood of the moving front. The agreement along the axial and diagonal cuts indicates that the approximation is not restricted to discontinuities aligned with the coordinate axes. The relative $L_2$ error is $4.22\times10^{-2}$.

\subsection{Euler system} \label{sec:euler_problems}

We next consider compressible Euler equations, where the solution may simultaneously contain shocks, contact discontinuities, and rarefaction waves. These problems provide a more demanding test, since different characteristic families produce qualitatively distinct nonsmooth structures.

For a one-dimensional inviscid calorically perfect gas, the Euler equations
are written in conservative form as
\begin{equation*}
    \frac{\partial \mathbf{U}}{\partial t} + \frac{\partial \mathbf{F}(\mathbf{U})}{\partial x}
    = \mathbf{0},\; \mathbf{U} =
    \begin{bmatrix}
        \rho\\ \rho u\\ E
    \end{bmatrix}, \;
    \mathbf{F}(\mathbf{U}) =
    \begin{bmatrix}
        \rho u\\ \rho u^2+p\\ u(E+p)
    \end{bmatrix}.
\end{equation*}
Here $\rho$, $u$, $p$, and $E$ denote the density, velocity, pressure, and
total energy per unit volume, respectively. The system is closed using the ideal gas equation of state
\begin{equation*}
    p = (\gamma-1) \left( E-\frac{1}{2}\rho u^2 \right), \; \gamma=1.4.
\end{equation*}
The corresponding characteristic speeds are
\begin{equation}
    \lambda_1=u-c, \quad \; \lambda_2=u, \quad \; \lambda_3=u+c, \quad \; c=\sqrt{\frac{\gamma p}{\rho}}, \label{eq:euler_1d_characteristics}
\end{equation}
where $c$ denotes the local speed of sound. The first and third characteristic families generate shocks or rarefaction waves, while the second is associated with contact discontinuities. Across a contact discontinuity, velocity and pressure remain continuous whereas the density may be discontinuous.

\subsubsection{Sod shock tube problem} \label{subsec:sod}

We first consider the Sod shock tube problem \cite{sod1978survey, toro2013riemann}, defined on $(x,t)\in[-0.5,0.5]\times[0,0.2]$ by
\begin{equation}
    (\rho,u,p)(x,0) =
    \begin{cases}
        (1,0,1), & x<0,\\[1mm]
        (0.125,0,0.1), & x\geq0.
    \end{cases} \label{eq:sod_initial_data}
\end{equation}
The initial discontinuity in density and pressure generates a left-propagating rarefaction, a contact discontinuity, and a right-propagating shock.
Across the contact discontinuity, density changes abruptly,
while velocity and pressure remain continuous.

\begin{figure}
    \centering
    \includegraphics[width=\textwidth]{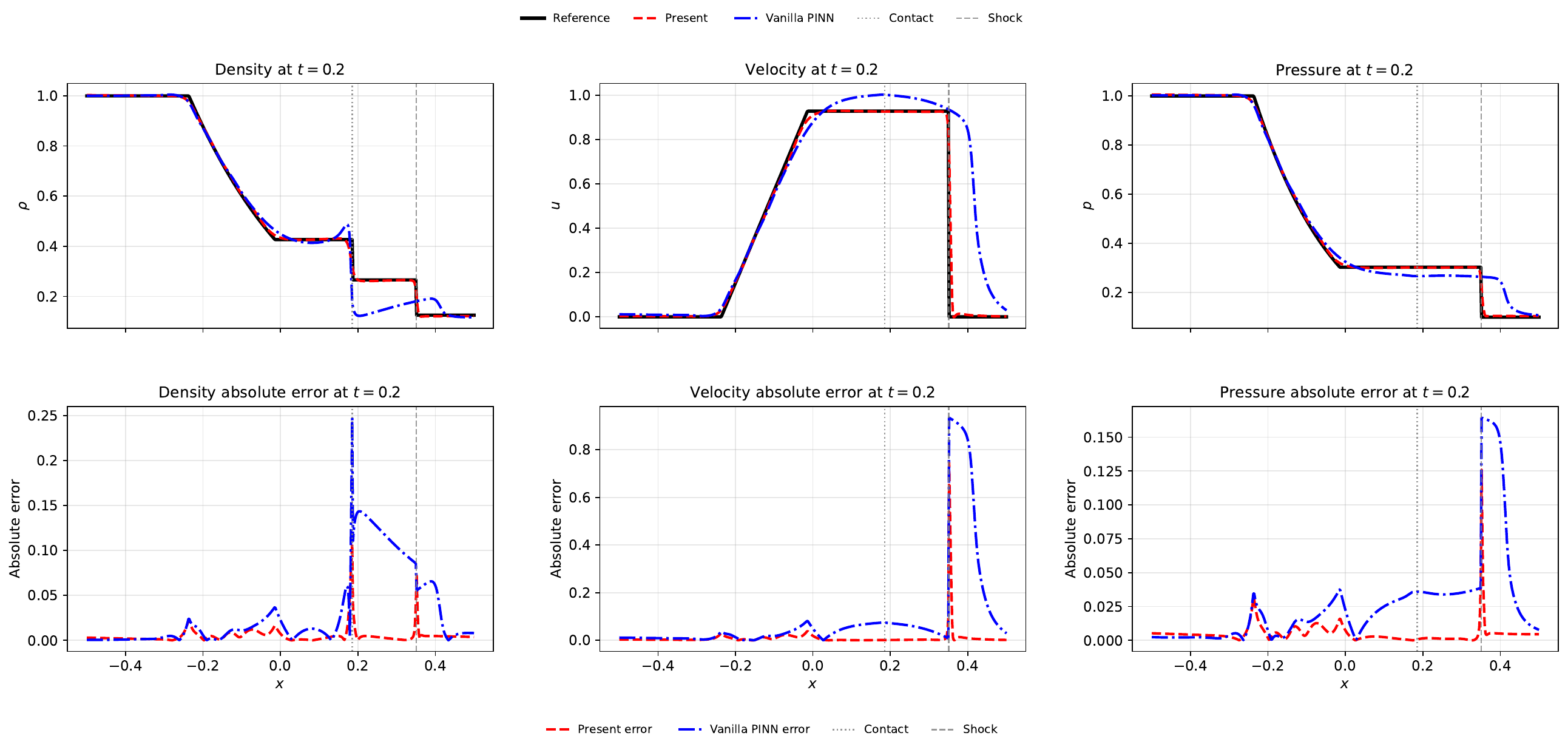}
    \caption{Sod shock tube problem with initial condition (Eq. \ref{eq:sod_initial_data}) at $t=0.2$: comparison of the proposed scheme with the exact Riemann solution and vanilla PINN for density $\rho$, velocity $u$, and pressure $p$.}
    \label{fig:sod_final_comparison}
\end{figure}

Figure~\ref{fig:sod_final_comparison} compares the prediction with the exact Riemann solution at $t=0.2$. All three waves are recovered: the smooth rarefaction, the density jump across the contact discontinuity, and the shock. In particular, the contact provides a distinct test from the shallow water dam-break case, since $\rho$ is discontinuous while $u$ and $p$ remain continuous across this wave.
At $t=0.2$, the relative $L_2$ errors in density, velocity, and pressure are $1.61\times10^{-2}$, $7.61\times10^{-2}$, and $1.53\times10^{-2}$, respectively. The velocity error is concentrated at the shock, where the velocity jumps by its full amplitude.

Xiong et al. \cite{xiong2022gradient} investigated the same Sod
shock tube problem using GW-PINN, with identical initial
conditions, spatial domain, and final time. They reported a mean
relative $L_2$ error of $1.76\times10^{-2}$ across density, velocity,
and pressure, which is lower than the corresponding value of $3.58\times10^{-2}$ obtained here.

\subsubsection{Shu--Osher shock--entropy wave interaction} \label{subsec:shu_osher}
\begin{figure}[H]
    \centering
    \includegraphics[width=\textwidth]{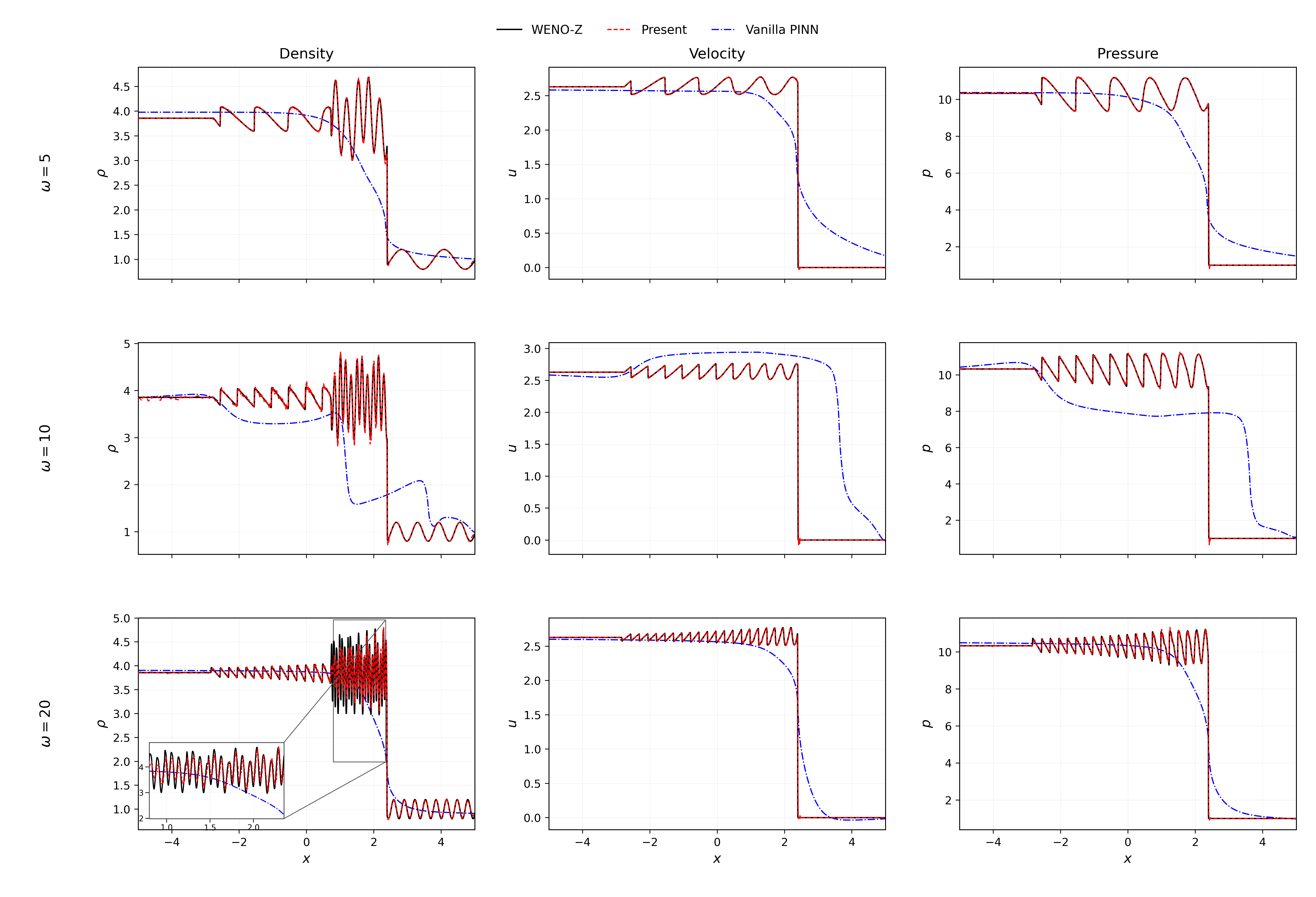}
    \caption{Solutions of the Shu--Osher shock--entropy wave interaction problem (Section~\ref{subsec:shu_osher}) at $t=1.8$. The rows correspond to $\omega=5$, $10$, and $20$, while the columns show density $\rho$, velocity $u$, and pressure $p$, respectively.} \label{fig:shu-osher}
\end{figure}

We consider the Shu--Osher shock--entropy wave interaction problem in the computational domain $(x,t)\in[-5.0,5.0]\times[0,1.80]$ introduced in \cite{shu1988efficient}.
The initial states are
\begin{equation*}
(\rho,u,p)(x,0) =
\begin{cases}
(3.857143,\;2.629369,\;10.33333),
& x<-4,\\[1mm]
\bigl(1+0.2\sin(\omega x),\;0,\;1\bigr),
& x\ge -4,
\end{cases}
\end{equation*}
where \(\omega=5\) corresponds to the classical Shu--Osher problem, while \(\omega=10\) and \(20\) provide increasingly oscillatory variants. Transmissive (zero-gradient) conditions are imposed at both ends of the domain. Since no closed-form solution is available, the predictions at $t=1.8$ are compared in Figure~\ref{fig:shu-osher} with a high-resolution WENO-Z reference solution \cite{BORGES20083191} computed with $N=4000$. The proposed scheme reproduces the overall wave structure at all three frequencies, although discrepancies become more pronounced in the oscillatory density region for $\omega=20$.
Table~\ref{tab:shu_osher_frequency_l2} shows that, as $\omega$ increases from 5 to 20, the relative density error increases approximately threefold, reflecting the
difficulty in resolving finer post-shock oscillations. In contrast, the velocity and pressure errors exhibit smaller variations.
\begin{table}[H]
\centering
\caption{Relative $L_2$ errors for the Shu--Osher problem at different frequencies $\omega$.} \label{tab:shu_osher_frequency_l2}
\setlength{\tabcolsep}{6pt}
\begin{tabular}{c c c c}
\toprule
$\omega$ & Density & Velocity & Pressure \\
\midrule
5  & $1.11\times10^{-2}$ & $1.85\times10^{-2}$ & $1.34\times10^{-2}$ \\
10 & $1.33\times10^{-2}$ & $1.34\times10^{-2}$ & $9.99\times10^{-3}$ \\
20 & $3.23\times10^{-2}$ & $1.20\times10^{-2}$ & $1.12\times10^{-2}$ \\
\bottomrule
\end{tabular}
\end{table}
 Zhao et al.~\cite{zhao2026um} considered the same problem for $\omega=5$, with identical initial data, domain, and final time. They reported relative $L_2$ errors in density of $9.38\times10^{-2}$ for a fixed-weight PINN and $3.68\times10^{-2}$ for UM-PINN, compared with $1.11\times10^{-2}$ for the proposed scheme. These values are not a strict ranking, because the networks and training budgets differ and the errors of UM-PINN are measured against a Rusanov finite volume solution, whereas a WENO-Z solution is used here. The cases $\omega=10$ and $20$ extend the test to increasingly oscillatory post-shock structures.
\subsubsection{Ablation study of solution descriptors}
\label{sec:descriptor_ablation}

To assess the contribution of individual descriptors, an
ablation study is performed for the Shu--Osher problem with
$\omega=20$. This configuration is particularly suitable
because it involves a strong shock interacting with
high-frequency density oscillations. The complete formulation
incorporating the relative gradient ($G$), local state
variation ($J$), and flow compression ($C$) descriptors is
compared with configurations obtained by excluding each
descriptor individually, while retaining the remaining
descriptors and training settings. A configuration with
unit residual weights is also considered.

\begin{figure}[H]
    \centering
    \includegraphics[width=\textwidth]
    {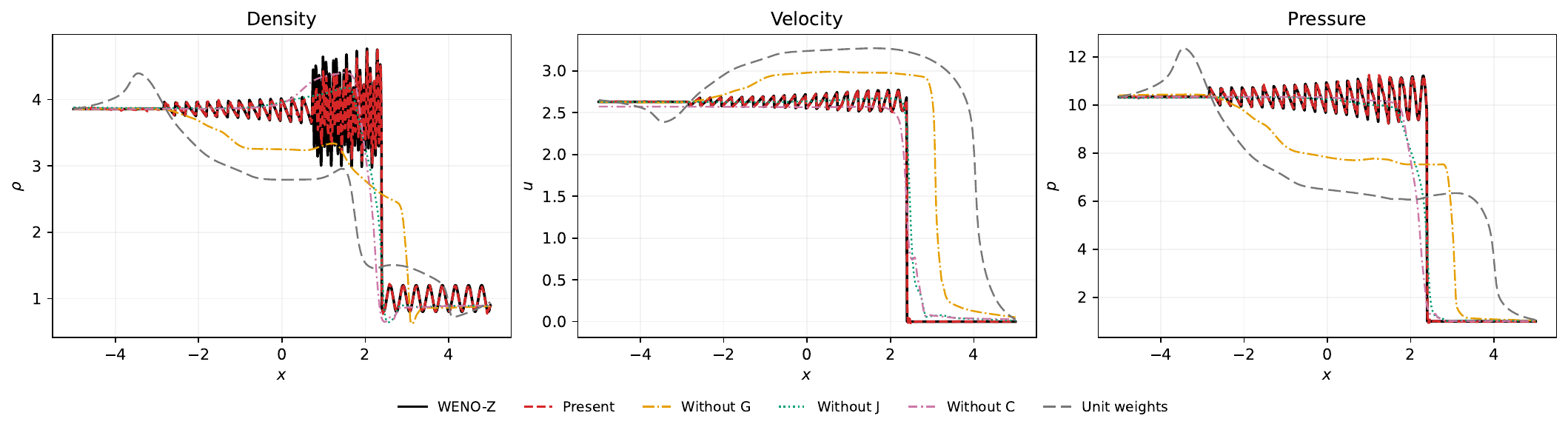}
    \caption{Comparison of density, velocity and pressure
    profiles for different descriptor configurations in
    the Shu--Osher problem with $\omega=20$ at $t=1.8$.}
    \label{fig:descriptor_ablation_profiles}
\end{figure}

Figure~\ref{fig:descriptor_ablation_profiles}  compares the
predicted solution profiles with the WENO-Z reference.
Removing the gradient descriptor results in substantial
deviations in the predicted wave structure, whereas the
configurations without the local variation or compression
descriptor retain the overall shock structure but exhibit
discrepancies in its resolution and the post-shock
oscillations.

\begin{figure}[H]
    \centering
    \includegraphics[width=\textwidth]
    {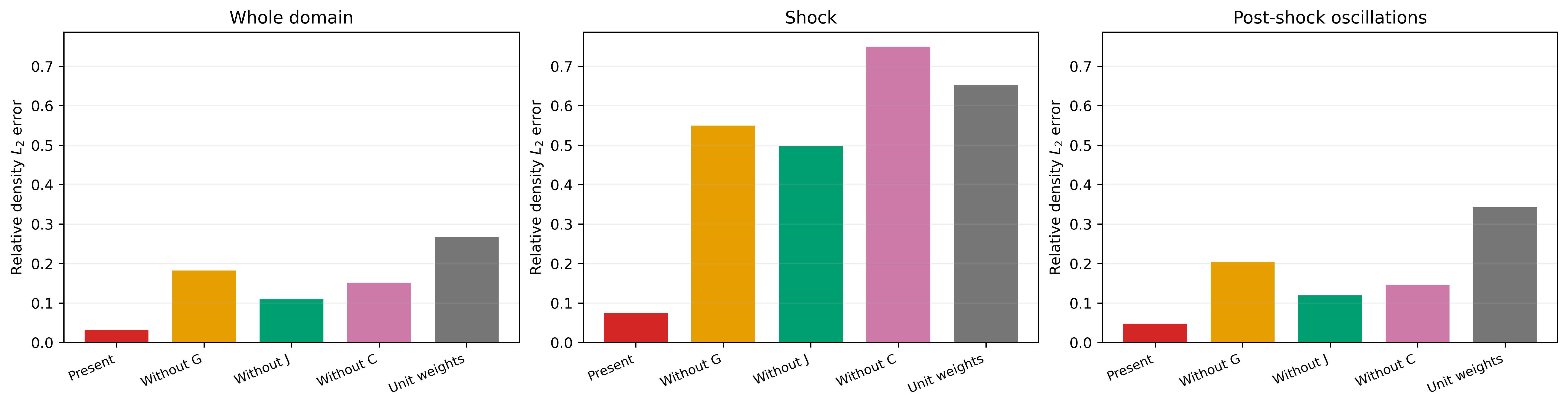}
    \caption{Relative $L_2$ errors in density over the
    entire computational domain, shock region and
    post-shock oscillatory region for different
    descriptor configurations.}
    \label{fig:descriptor_ablation_errors}
\end{figure}

To distinguish the contributions of the descriptors across  different solution structures, the relative $L_2$ error in  density is additionally evaluated within the shock region  $[x_s-0.12,x_s+0.12]$ and the post-shock oscillatory region  $[x_s-3,x_s-0.25]$, where $x_s$ denotes the shock location
identified from the reference solution. These diagnostic intervals are selected to distinguish  the immediate shock transition from the oscillatory  structures behind it and are kept fixed across all  configurations to ensure a consistent comparison. As observed in  Figure~\ref{fig:descriptor_ablation_errors}, among the  individual descriptor omissions, excluding $G$ results  in the largest errors over the entire domain and the  post-shock oscillatory region, whereas excluding $C$  produces the largest error within the shock region.  The exclusion of $J$ also affects the resolution of  local solution variations. These observations suggest that the descriptors play complementary roles in different flow structures.
Table~\ref{tab:descriptor_ablation} reports the relative
$L_2$ errors in density, velocity and pressure for the
different configurations. For this problem, the unit-weight configuration produces the largest errors over the whole domain, and the full set of descriptors yields the lowest. All configurations were trained once with the same random seed.
\begin{table}[H]
\centering
\caption{Relative $L_2$ errors for different configurations
of the Shu--Osher problem with $\omega=20$ at $t=1.8$.}
\label{tab:descriptor_ablation}
\begin{tabular}{lccc}
\toprule
Method & $\rho$ & $u$ & $p$ \\
\midrule
BLEND-PINN (full descriptors)
& $3.23\times10^{-2}$
& $1.20\times10^{-2}$
& $1.12\times10^{-2}$ \\

Without $G$
& $1.82\times10^{-1}$
& $3.50\times10^{-1}$
& $2.50\times10^{-1}$ \\
Without $J$
& $1.11\times10^{-1}$
& $9.06\times10^{-2}$
& $9.71\times10^{-2}$ \\
Without $C$
& $1.52\times10^{-1}$
& $7.92\times10^{-2}$
& $1.36\times10^{-1}$ \\
Unit weights
& $2.67\times10^{-1}$
& $5.66\times10^{-1}$
& $3.68\times10^{-1}$ \\
\bottomrule
\end{tabular}
\end{table}
\subsubsection{Woodward--Colella interacting blast waves}
\label{subsec:woodward_colella}

We next consider the Woodward--Colella interacting blast wave problem
\cite{1360855571522217472}, a test involving strong shock interactions and highly compressed flow structures. The problem is defined on $(x,t)\in[0,1]\times[0,0.038]$ with
\begin{equation}
    \rho(x,0)=1,\; u(x,0)=0,\;
    p(x,0)=
    \begin{cases}
        1000, & 0\leq x<0.1,\\
        0.01, & 0.1\leq x\leq0.9,\\
        100,  & 0.9<x\leq1.
    \end{cases} \label{eq:wc_initial_data}
\end{equation}
Reflecting wall boundary conditions are imposed at both ends,
\begin{equation}
    u(0,t)=u(1,t)=0,\; \rho_x(0,t)=\rho_x(1,t)=0,\; p_x(0,t)=p_x(1,t)=0.
    \label{eq:wc_reflecting_bc}
\end{equation}
The large pressure contrasts generate strong blast waves that undergo
reflection and subsequent nonlinear interaction:
the two blast-generated shocks collide at $t\approx0.026$, and the
rarefactions reflect from the walls at $t\approx0.003$ (left) and
$t\approx0.009$ (right), so the reflecting conditions~\eqref{eq:wc_reflecting_bc} act throughout the simulation. The flow
contains shocks, contact discontinuities, and thin compressed layers that are particularly sensitive to numerical diffusion and spurious oscillations
\cite{leveque2002finite, toro2001shock, 1360855571522217472}. Accurately resolving these structures
provides a demanding test of the proposed strategy.

\begin{figure}[H]
    \centering
    \includegraphics[width=\linewidth]{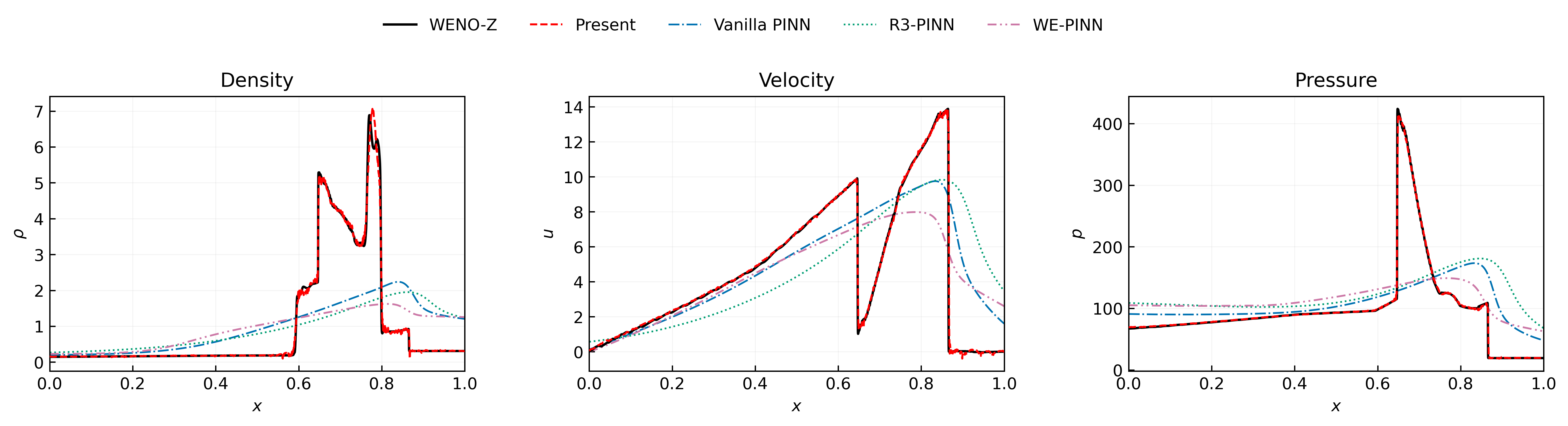}
    \caption{Comparison of the density, velocity, and pressure profiles for the
Woodward--Colella blast-wave problem at $t=0.038$ using WENO-Z,
vanilla PINN, R3-PINN, PINNs-WE, and the proposed scheme.}
    \label{fig:woodward}
\end{figure}

Figure~\ref{fig:woodward} compares the proposed scheme with other PINN formulations for this problem.
R3-PINN~\cite{daw2022mitigating} and PINNs-WE~\cite{liu2024discontinuity} were not originally tested on this benchmark, and their formulations are adapted here for comparison. The proposed scheme closely follows the WENO-Z reference solution, capturing sharp discontinuities and density peaks, whereas the other PINN formulations produce considerably smoother profiles.  To accommodate the greater complexity of the interacting blast waves and the narrow compressed regions, SolutionNet, R3-PINN, and PINNs-WE employ six hidden layers with 192 neurons per layer and GELU activations. Training is performed using Adam with an initial learning rate of $7\times10^{-4}$, a batch size of 8192, and 30,000 iterations.

Table~\ref{tab:woodward_comparison} shows that the proposed scheme achieves substantially lower relative $L_2$ errors in all three variables than the competing formulations under these settings. Although the main interacting wave structures are recovered, noticeable discrepancies remain near the narrow density peak, indicating the difficulty of resolving
strongly compressed regions.
\begin{table}[H]
\centering
\caption{Relative $L_2$ errors for the Woodward--Colella
interacting blast-wave problem at $t=0.038$.}
\label{tab:woodward_comparison}
\begin{tabular}{lccc}
\toprule
Method & Density ($\rho$) & Velocity ($u$) & Pressure ($p$) \\
\midrule
BLEND-PINN & $7.73\times10^{-2}$ & $5.95\times10^{-2}$ & $3.47\times10^{-2}$ \\
Vanilla PINN & $6.99\times10^{-1}$ & $4.00\times10^{-1}$ & $5.16\times10^{-1}$ \\
R3-PINN      & $7.47\times10^{-1}$ & $5.47\times10^{-1}$ & $5.95\times10^{-1}$ \\
PINNs-WE & $7.31\times10^{-1}$ & $4.19\times10^{-1}$ & $5.00\times10^{-1}$ \\
\bottomrule
\end{tabular}
\end{table}

\subsection{Two-dimensional Euler system}

For the two-dimensional tests, the governing equations take the form
\begin{equation*}
\frac{\partial \mathbf{U}}{\partial t} +\frac{\partial \mathbf{F}(\mathbf{U})}{\partial x} +\frac{\partial \mathbf{G}(\mathbf{U})}{\partial y} =\mathbf{0}, \;
\mathbf{U}=
\begin{bmatrix}
\rho\\ \rho u\\ \rho v\\ E
\end{bmatrix}, \;
\mathbf{F}(\mathbf{U})=
\begin{bmatrix}
\rho u\\ \rho u^2+p\\ \rho uv\\ u(E+p)
\end{bmatrix}, \;
\mathbf{G}(\mathbf{U})=
\begin{bmatrix}
\rho v\\ \rho uv\\ \rho v^2+p\\ v(E+p)
\end{bmatrix}.
\end{equation*}

In this case,
\begin{equation*}
    E = \frac{p}{\gamma - 1} + \frac{1}{2}\rho\left(u^2+v^2\right), \; \mathbf{V} = (\rho,u,v,p)^{\mathsf T}.
\end{equation*}
Here, $\mathbf{U}$ denotes the vector of conservative
variables, while $\mathbf{F}(\mathbf{U})$ and
$\mathbf{G}(\mathbf{U})$ represent the flux vectors in
the $x$ and $y$ directions, respectively. The vector
$\mathbf{V}$ contains the primitive variables, where
$\rho$ is the density, $(u,v)$ are the velocity components,
$p$ is the pressure, and $E$ is the total energy per
unit volume. The parameter $\gamma$ denotes
the ratio of specific heats.

\subsubsection{Four-state Riemann problem}
\label{subsec:riemann2d}

The initial data correspond to a modified configuration of the four state
two-dimensional Riemann problem discussed by Lax and Liu
\cite{lax1998solution} and Kurganov and Tadmor
\cite{kurganov2002solution}, following Wang et al. \cite{Wang2023},
on $(x,y)\in[0,1]\times[0,1]$. In primitive variables
$\mathbf{V}=(\rho,u,v,p)^T$,
\begin{equation}\label{eq:riemann2d_ic}
\mathbf{V}(x,y,0)=
\begin{cases}
(1.5,0,0,1.5)^T, & x\geq0.8,\; y\geq0.8,\\
(0.5323,1.206,0,0.3)^T, & x<0.8,\; y\geq0.8,\\
(0.138,1.206,1.206,0.029)^T, & x<0.8,\; y<0.8,\\
(0.5323,0,1.206,0.3)^T, & x\geq0.8,\; y<0.8.
\end{cases}
\end{equation}
The ratio of specific heats is $\gamma=1.4$. Zero-normal-gradient
boundary conditions are imposed on all four sides, and the solution is
evaluated at $t=0.8$.

The four quadrant states generate interacting shock waves. Their nonlinear
interaction produces sharply curved fronts, slip lines and fine-scale
vortical structures. The extended simulation time allows further
development of these structures. This example is more demanding than a one-dimensional Riemann problem, because the wave fronts are not aligned with the coordinate directions and several discontinuities interact simultaneously.

The reference solution is computed on a $400\times400$ grid using
fifth-order WENO-Z reconstruction \cite{BORGES20083191},
global Lax--Friedrichs flux splitting, and third-order
strong-stability-preserving Runge--Kutta (SSP-RK3) time
integration \cite{shu1988efficient}.

\begin{figure}[H]
    \centering
    \includegraphics[width=\textwidth]{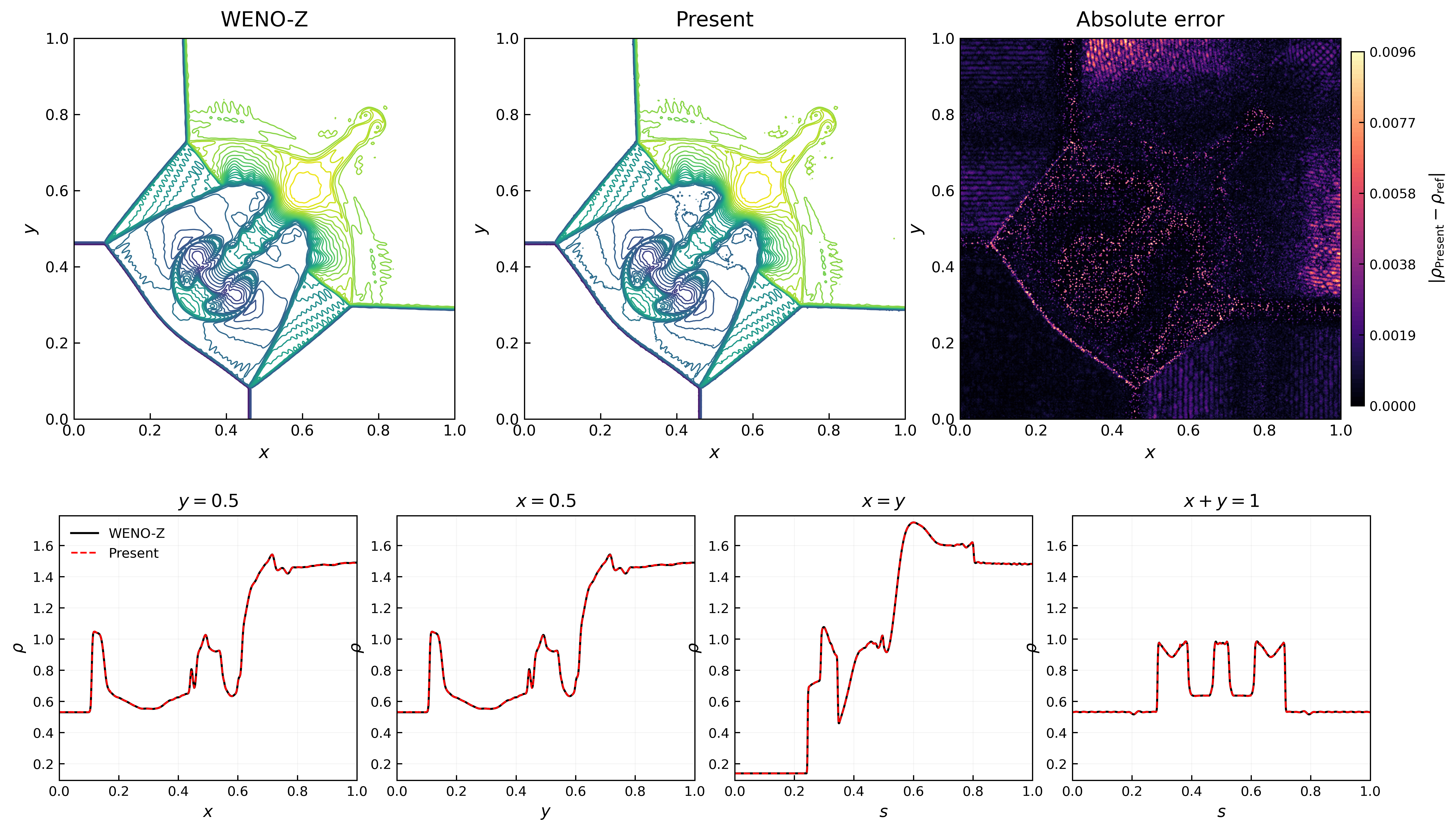}
    \caption{Comparison of the proposed scheme and WENO-Z solutions for the
    two-dimensional four-state Riemann problem (Eq.~\ref{eq:riemann2d_ic}) at $t=0.8$. The upper row shows the reference density, predicted density, and absolute density error, while the lower row compares density profiles along $y=0.5$, $x=0.5$, $x=y$, and $x+y=1$. Density contours use 40 uniformly
    spaced levels with the Viridis colour map, and the absolute error uses 80 uniformly spaced levels with the Magma colour map, capped at its $99.5$th percentile.} \label{fig:2dReimann}
\end{figure}

Figure~\ref{fig:2dReimann} shows the predicted density  field and the corresponding pointwise absolute error. The density profiles along the horizontal and vertical  cuts indicate good agreement in the location of the
discontinuities, while the diagonal cuts provide a  closer assessment of the structures formed in the  interaction region. The relative $L_2$ errors in
$\rho$, $u$, $v$, and $p$ are $2.22\times10^{-3}$,  $6.95\times10^{-3}$, $7.24\times10^{-3}$, and  $2.88\times10^{-3}$, respectively.

\subsubsection{Rayleigh--Taylor instability}
We consider the two-dimensional Rayleigh--Taylor
instability on
$(x,y,t)\in[0,1/4]\times[0,1]\times[0,1.95]$
with $\gamma=5/3$. The Euler system is augmented by
a unit gravitational acceleration in the positive
$y$ direction, yielding the balance law
\begin{equation}\label{RT}
\frac{\partial\mathbf{U}}{\partial t}
+\frac{\partial\mathbf{F}(\mathbf{U})}{\partial x}
+\frac{\partial\mathbf{G}(\mathbf{U})}{\partial y}
=\mathbf{S}(\mathbf{U}),
\;
\mathbf{S}(\mathbf{U})=
\begin{pmatrix}
0\\
0\\
\rho\\
\rho v
\end{pmatrix}.
\end{equation}
The source terms $\rho$ and $\rho v$ represent the
gravitational force and its work rate per unit
volume, respectively.

The initial primitive variables are prescribed as
\[
\rho(x,y,0)=
\begin{cases}
2, & y<0.5,\\
1, & y\geq 0.5,
\end{cases}
\quad
u(x,y,0)=0,
\]
\[
p(x,y,0)=
\begin{cases}
2y+1, & y<0.5,\\
y+1.5, & y\geq 0.5,
\end{cases}
\quad
v(x,y,0)=-0.025\,c\cos(8\pi x),
\]
where $c=\sqrt{\gamma p/\rho}$ is the local speed of sound. Reflective
boundary conditions are imposed along the vertical boundaries
($u=0$, $\partial_x\rho=\partial_x v=\partial_x p=0$ at
$x=0,\tfrac14$), while the hydrostatic states
$(\rho,u,v,p)=(2,0,0,1)$ at $y=0$ and $(1,0,0,2.5)$ at $y=1$ are imposed.

\begin{figure}[H]
    \centering
    \includegraphics[width=\textwidth]{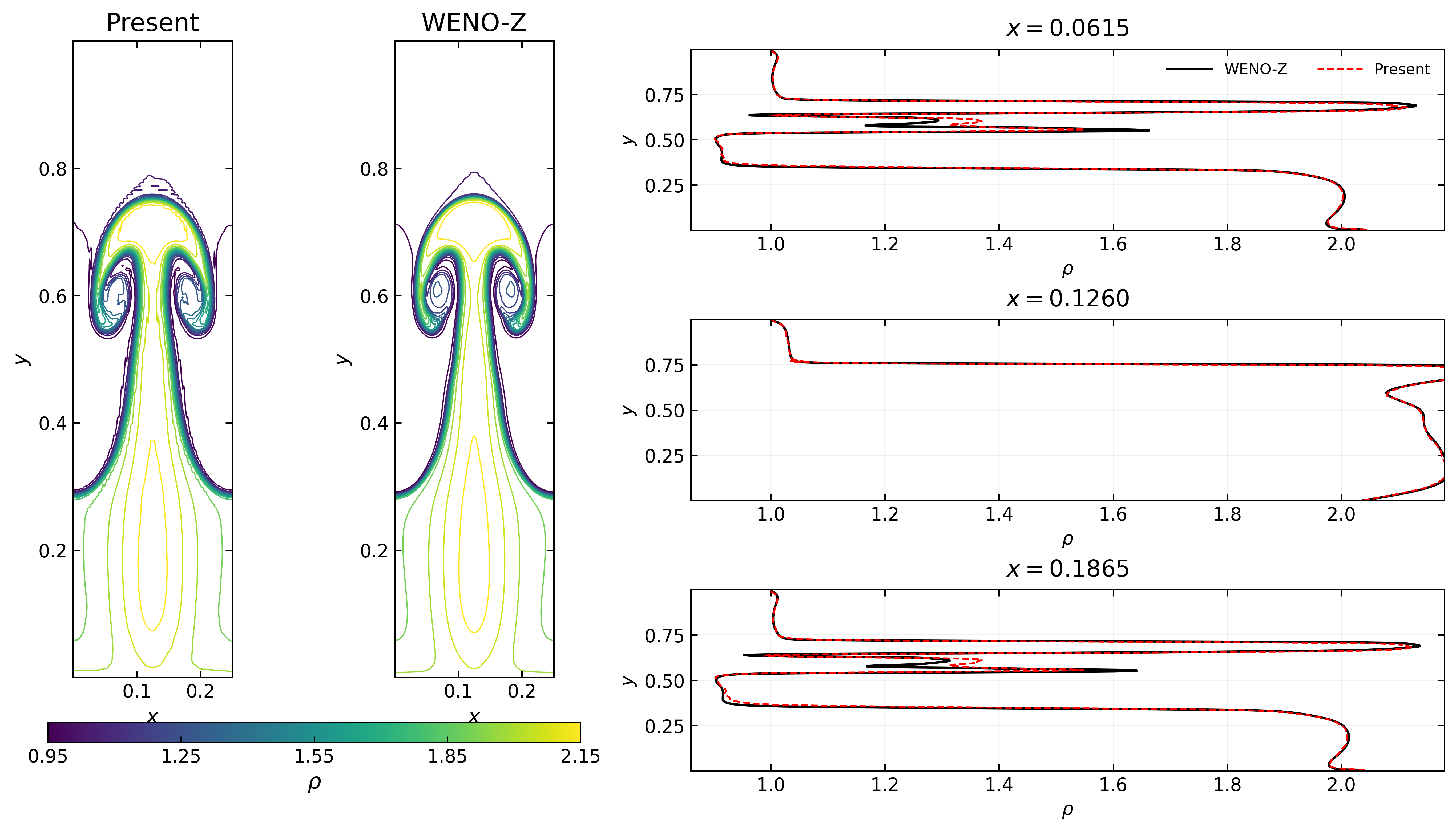}
    \caption{Rayleigh--Taylor instability (Eq.~\eqref{RT}) at $t=1.95$: density contours of the WENO-Z reference solution \cite{bhise2019efficient} computed with $N=400$ points and of the proposed scheme, together with vertical density profiles at $x=0.0615$, $0.1260$, and $0.1865$.} \label{fig:Rayleigh}
\end{figure}

Figure \ref{fig:Rayleigh} presents the predicted density contours and vertical density profiles at $t=1.95$. The solution exhibits the characteristic nonlinear deformation of the density interface, with the denser fluid penetrating in the direction of the imposed acceleration and the lighter
fluid moving in the opposite direction. Although good agreement is
observed along the central vertical profile, local
discrepancies remain near the rolled-up interface
along the outer profiles. The relative $L_2$ error
in density is $2.60\times10^{-2}$.
\subsection{Discussion and limitations}
An important aspect of the proposed formulation is its treatment of the regularity mismatch between a smooth neural network
approximation and a potentially discontinuous physical solution. The proposed scheme does not eliminate this mismatch or modify the regularity of the neural approximation. Instead, it redistributes the contribution of the strong-form residual according to the local solution structure, thereby reducing the influence of residuals associated
with steep transitions during optimization.

The effect of the residual weighting is examined directly for the dam-break and Shu--Osher problems. In both cases, the default configuration gives lower errors than unit weights. For the dam-break problem, however, this improvement depends on the weight floor, and some values of $w_{\min}$ give larger errors than unit weights. Moreover, each configuration was trained only once. Repeated runs with different random seeds are therefore required to establish the consistency of the improvement.

The numerical results also reveal certain limitations.
In the Shu--Osher problem, the increasing density error
with frequency indicates a reduced ability to resolve
fine-scale oscillatory structures. Similarly, discrepancies
near the narrow density peak in the Woodward--Colella
problem and the rolled-up interface in the Rayleigh--Taylor
instability indicate that residual modulation alone may
not provide sufficient resolution of small-scale flow
features. Furthermore, since the descriptors respond
to local solution variations, they may also identify
regions containing steep but smooth structures. The
distinction between such regions and genuine discontinuities
remains an important consideration in the design of
the weighting mechanism.

Although the proposed formulation retains a positive
contribution from each governing equation residual,
local residual modulation does not explicitly guarantee
integral conservation or entropy admissibility.
Incorporating such constraints, together with adaptive
sampling and improved feature representation, could
further strengthen the formulation.

\section{Conclusion and future scope}\label{sec:conclusion}

In this work, we developed BLEND-PINN, a bi-network physics-informed neural network for hyperbolic conservation and balance laws with nonsmooth solutions. The scheme learns spatially and temporally varying, equation-wise residual weights from normalized and detached solution descriptors. The two-network architecture enables adaptive residual enforcement without prescribing a weighting function or directly supplying PDE residual magnitudes to the auxiliary network.

The numerical investigations demonstrate the applicability  of the formulation to one- and two-dimensional problems  involving shocks, rarefactions, contact discontinuities,  source terms, and nonlinear wave interactions. For the dam-break and Shu--Osher problems, the default configuration gives lower errors than unit weights, although the dam-break results show that the gain depends on the weight floor. Resolving fine-scale oscillations and strongly compressed regions remains challenging.

An important direction for future research is to combine  descriptor-based residual modulation with integral  conservation and entropy constraints. In particular, additional control-volume residuals could enforce conservation across regions containing discontinuities, where pointwise residual enforcement is locally moderated. Domain decomposition with piecewise smooth neural
approximations and appropriate interface conditions could further address the regularity mismatch between neural approximations and discontinuous solutions.

Further investigations may consider adaptive probe distances, directional descriptors, and adaptive collocation strategies to improve the resolution of
fine-scale structures. Extending the formulation to practical problems, such as dam-break flows over irregular terrain with moving wet-dry interfaces,
would provide a more comprehensive assessment of its applicability beyond canonical benchmarks.

\section*{Funding}
    This research did not receive any specific grant from funding agencies in the public, commercial, or not-for-profit sectors.

\end{document}